\documentclass[aps,prb,twocolumn,floatfix,nofootinbib,10pt,longbibliography]{revtex4-2}
\usepackage{amsmath,amssymb,bm}
\usepackage{graphicx}
\usepackage{booktabs}
\usepackage{array}[=2016-10-06]
\usepackage{needspace}
\usepackage{xcolor}
\usepackage[colorlinks=true,linkcolor=blue!50!black,citecolor=blue!50!black,urlcolor=blue!50!black]{hyperref}
\usepackage[T1]{fontenc}
\usepackage{lmodern}
\usepackage{textcomp}

\hypersetup{pdftitle={Vibe-LCAO-DFT: Fast GPU hybrid DFT for metal-containing devices at thousand-atom scale, written by an AI agent},pdfauthor={Atsushi Takigawa, Akihide Hayashi, Iori Kurata}}

\newcommand{\bohr}{a_0}
\newcommand{\kB}{k_{\mathrm B}}
\newcommand{\rvec}{\mathbf r}
\newcommand{\Gvec}{\mathbf G}
\newcommand{\kvec}{\mathbf k}
\newcommand{\Rvec}{\mathbf R}
\newcommand{\Tr}{\mathrm{Tr}}
\newcommand{\ord}[1]{\mathcal{O}(#1)}
\newcommand{\code}{Vibe-LCAO-DFT}
\newcommand{\Ysym}{\ensuremath{\bigcirc}}
\newcommand{\Psym}{\ensuremath{\triangle}}
\newcommand{\Nsym}{\ensuremath{\times}}
\newcommand{\sio}{SiO$_2$}
\newcommand{\hfo}{HfO$_2$}
\newcommand{\hdr}[2]{\begin{tabular}[b]{@{}r@{}}#1\\#2\end{tabular}}
\newcommand{\suppsec}[2]{\par\Needspace{5\baselineskip}\vspace{0.6em}\begingroup\raggedright\hyphenpenalty=10000 \exhyphenpenalty=10000 \noindent\textbf{#1\quad #2}\par\endgroup\vspace{0.2em}\nopagebreak}

\input{glyphtounicode}
\begin{document}
\addtolength{\skip\footins}{-3pt}\widowpenalty=10000 \clubpenalty=10000

\title{\code: Fast GPU hybrid DFT for metal-containing devices\\
at thousand-atom scale, written by an AI agent}

\author{Atsushi Takigawa}
\thanks{This work was done while A.~T. was an intern at Preferred Networks, Inc.}
\affiliation{Institute for Materials Research, Tohoku University, 2-1-1 Katahira, Aoba-ku, Sendai 980-8577, Japan}
\affiliation{Graduate School of Engineering, Tohoku University, 6-6 Aramaki Aoba, Aoba-ku, Sendai 980-8579, Japan}
\author{Akihide Hayashi}
\affiliation{Preferred Networks Inc., 1-6-1, Otemachi, Chiyoda-ku, Tokyo, 100-0004, Japan}
\author{Iori Kurata}
\email[Corresponding author: ]{kurata@preferred.jp}
\affiliation{Preferred Networks Inc., 1-6-1, Otemachi, Chiyoda-ku, Tokyo, 100-0004, Japan}

\begin{abstract}
Predicting metal-containing interfaces, such as high-$k$/metal-gate (HKMG) stacks, accurately requires HSE06 calculations at the scale of $\sim\!10^3$ atoms.
For this, the density matrix must be obtained at a lower cost than diagonalization (which grows as the cube of the number of atoms) by a method that also works for metals, and the HSE06 exchange matrix must be built with linear scaling.
Using an agent based on a large language model, and without any human reading the code, we developed \code{}, a density-functional-theory code based on a linear combination of atomic orbitals (LCAO), which satisfies these three conditions, from scratch in C++ and CUDA in about five weeks.
It combines existing, well-established methods: the exchange matrix is obtained as the solution of local Poisson equations for each pair of orbitals, the density matrix is obtained by the pole expansion and selected inversion (PEXSI) method, and the calculation runs on GPUs.
As one verification of the agent-generated code, the mean absolute percentage error of the HSE06 band gaps of 22 bulk semiconductors and insulators with respect to experiment is 17.1\%, comparable to 14.7\% for ABACUS.
We also independently constructed an Si$|$\sio{}$|$\hfo{}$|$TiN stack with the same number of atoms (748) but a different atomic arrangement from the HKMG stack of a previous study; the HSE06 calculation converged in 3.99~h on a single V100 GPU (the previous study reports 9~h, estimated to be on CPUs).
A cell of 2,992 atoms, extended $2\times2$ in the plane, met the stopping criteria set for the density residual and the exchange update in 25 iterations and 74.0~min on eight H200 GPUs, which brings HSE06 calculations of metal-containing interfaces within a few hours.

\end{abstract}

\maketitle

\section{Introduction}\label{sec:intro}
As semiconductor devices continue to shrink, the properties of a device are increasingly determined by material interfaces.
A representative example is the high-$k$/metal-gate (HKMG) gate stack, in which an interfacial \sio{} layer, a high-permittivity oxide such as \hfo{}, and a metal electrode such as TiN are stacked, each a few nanometers thick, on a Si channel.
The threshold voltage and the leakage current are governed by the band offsets between the layers and by the effective work function of the metal electrode~\cite{Prodhomme2011,Khomyakov2021}.
Predicting these quantities from first principles requires a single cell that contains an amorphous oxide, the transition layers at the interfaces, and the metal electrode, with each layer thick enough to recover the bulk electronic structure in its interior; the system then comprises $\sim\!10^3$ atoms.

The accuracy of such calculations is determined mostly by the exchange-correlation functional.
The generalized gradient approximation (PBE) is inexpensive but systematically underestimates the band gaps of semiconductors and insulators~\cite{Paier2006}.
Without correct band gaps, the band offsets at an interface cannot be trusted quantitatively either.
The screened hybrid functional HSE06 is the standard choice that largely remedies this problem~\cite{Heyd2003,Krukau2006}.
However, HSE06 contains exact exchange, and its cost is orders of magnitude larger than that of PBE.

To solve with HSE06 a system such as an HKMG stack, in which oxide and semiconductor layers that require an accurate band gap share a cell with a gapless metal electrode, three conditions must be satisfied simultaneously.
First, the calculation of the density matrix must not assume the existence of a gap.
A system with a metal electrode has no gap as a whole, so linear-scaling methods that rely on the exponential decay of the density matrix or on a gap between occupied and unoccupied states~\cite{Bowler2012} cannot be used as they are.
Second, the density matrix must be computed without diagonalization, at a cost that grows more slowly than the cube of the number of atoms $N$.
The cost of solving the eigenvalue problem directly grows as $\ord{N^3}$ and dominates at the scale of $10^3$ atoms.
Third, the exchange matrix must be built with linear scaling, that is, at a cost proportional to the system size.
This condition is difficult to satisfy with plane-wave bases, which are widely used in first-principles calculations: a plane-wave basis requires a calculation for every pair of occupied orbitals, and even with the adaptively compressed exchange (ACE) operator the cost grows roughly as $\ord{N^3}$ and the memory as $\ord{N^2}$~\cite{Lin2016}.\looseness=-1

Most existing methods satisfy only some of these conditions (Table~\ref{tab:codes}).
Codes based on numerical atomic orbitals or Gaussian bases~\cite{LinP2021,Levchenko2015,Guidon2010} satisfy the third condition by virtue of the localized basis, but obtain the density matrix by diagonalization.
The pole expansion and selected inversion method (PEXSI)~\cite{Lin2009,Lin2013} applies to metals and avoids $\ord{N^3}$, thereby satisfying the first and second conditions, but has mainly been combined with semilocal functionals.
CP2K, ABACUS, and SIESTA/HONPAS do not forbid the combination of PEXSI and exact exchange in their inputs, but to the best of our knowledge no self-consistent-field (SCF) calculation combining them has been reported, and all PEXSI implementations are for CPUs.
For the HKMG stack itself, QuantumATK reported a 748-atom stack calculated with HSE06 in a localized basis of single-zeta plus polarization (SZP) quality with a run time of 9~h, and 45~h on 40 cores for a 2,992-atom cell extended $2\times2$ laterally~\cite{Khomyakov2021}.

\begin{table*}[t]
\caption{The three conditions and the main codes. The columns mean the following. Metals: can the density matrix be obtained without a gap? Low order: is the cost of computing the density matrix lower than the $\ord{N^3}$ of diagonalization? Exchange: is there exact exchange whose build cost is proportional to the system size? ``Simultaneous'' indicates whether a published example uses all three in the same self-consistent calculation; where they can merely be combined in the input, we wrote ``possible in input''. GPU indicates whether the paths responsible for the three conditions run on a GPU. ``Not possible'' mostly denotes the absence of a feature, not that the code stops at the input stage. Symbols: \Ysym{}, available and satisfying the condition; \Psym{}, satisfying it only in part or under a restriction (for example a cost that is reduced but not linear, a linearity that depends on the gap, or GPU support for only some of the paths); \Nsym{}, not available; ---, the paths for the three conditions do not run on a GPU (GPU column; see Remarks for exceptions). In the Low order column, \Psym{} is also given where the cost scales as $\ord{N^2}$ if other constraints apply: for CP2K, no significant advantage over diagonalization has been reported for 3D bulk, and for ABACUS the density matrix is held as a dense array (both in Remarks).}
\label{tab:codes}
\footnotesize
\setlength{\tabcolsep}{3pt}
\renewcommand{\arraystretch}{1.12}
\begin{tabular}{@{}>{\raggedright\arraybackslash}p{2.0cm}>{\raggedright\arraybackslash}p{2.4cm}>{\raggedright\arraybackslash}p{2.8cm}>{\raggedright\arraybackslash}p{2.8cm}>{\raggedright\arraybackslash}p{1.9cm}>{\centering\arraybackslash}p{0.75cm}>{\raggedright\arraybackslash}p{3.8cm}@{}}
\toprule
Code & Metals & Low order & Exchange & Simultaneous & GPU & Remarks \\
\midrule
CP2K & \Ysym{} PEXSI & \Psym{} at most $\ord{N^2}$ & \Ysym{} HFX / RI-HFXk & possible in input~\cite{Kuhne2020} & --- & For 3D bulk the implementer himself reports that it is ``not significantly more efficient than diagonalization''~\cite{Seewald2015}. $\Gamma$ point only when combined with LS\_SCF. PEXSI is CPU only (RI-HFX is GPU-enabled). \\
FHI-aims + ELSI & \Ysym{} PEXSI & \Ysym{} $\ord{N^2}$ in 3D~\cite{FHIaimsManual} & \Psym{} RI-LVL (linearity depends on the gap) & unknown (no published example)~\cite{Kokott2024,Yu2018} & --- & Source not public. Both PEXSI and exchange build are CPU only. \\
ABACUS & \Ysym{} PEXSI ($\Gamma$ point) & \Psym{} $\ord{N^2}$ in both operations and memory in 3D & \Ysym{} LibRI (HFX build is linear)~\cite{LinP2021} & possible in input & --- & Keeps the density matrix and the energy-density matrix as dense $N_{\rm orb}^2$ arrays. Only dense diagonalization is GPU-enabled. \\
SIESTA / HONPAS & \Ysym{} PEXSI & \Ysym{} $\ord{N^2}$ in 3D~\cite{Lin2014} & \Ysym{} HONPAS (not merged into SIESTA proper; MR !518 is a draft)~\cite{Pouillon2026} & possible in input (no example) & --- & GPU support only for ELPA. \\
DGDFT / PWDFT & \Ysym{}~\cite{Hu2015} & DGDFT \Ysym{} ($\ord{N^2}$ in 3D) / PWDFT \Nsym{} & \Nsym{} The DG in the public code supports only LDA/PBE & not possible & \Psym{} & GPU only on the plane-wave PWDFT path. The public release 1.0 includes neither DG nor PEXSI. \\
CONQUEST & \Nsym{} $\ord{N}$ assumes a gap~\cite{Nakata2020}; metals only by diagonalization, $\ord{N^3}$ & only for systems with a gap & \Nsym{} only PBE0 and HF; $\ord{N^3}$ even with contraction-reduction integrals (CRI) & not possible & \Psym{} & GPU only for diagonalization via ELPA. Specifying HSE through libxc does not add exact exchange. \\
ONETEP & \Ysym{} EDFT (EDFT itself is $\ord{N^3}$) & \Ysym{} AQuA-FOE & \Nsym{} no screened hybrids; exact exchange assumes open boundaries~\cite{Prentice2020} & not possible & \Ysym{} & OpenACC (practical since v8.1). GPU porting of sparse matrix products is immature. \\
QuantumATK (bulk, slab) & \Ysym{} PEXSI & \Ysym{} PEXSI / Chebyshev are $\ord{N^2}$ & \Ysym{} PARI & possible in input & --- & GPU: direct diagonalization and exact exchange (PARI); GPU PEXSI not confirmed (no combined report). \\
\textbf{\code{} (this work)} & \Ysym{} PEXSI & \Ysym{} avoids diagonalization. Measured $N^{2.3}$ for bulk Si (3D) and $N^{2.8}$ for the laterally extended HKMG stack (measurement conditions in Sec.~\ref{sec:scaling}) & \Ysym{} local-box Poisson solution for each pair (build time) & \textbf{example given} & \Ysym{} & Periodic supercell (orthorhombic, $\Gamma$ point); 748 atoms on one V100, 2,992 atoms on eight H200. \\
\bottomrule
\end{tabular}
\end{table*}

In this work we developed \code{}, a density-functional-theory code based on a linear combination of atomic orbitals (LCAO) that satisfies the three conditions simultaneously.
The exchange matrix is built by solving the screened Poisson equation in a local box for each pair of numerical atomic orbitals, which makes the build cost proportional to the system size.
The density matrix is obtained by PEXSI, so that metallic systems are treated without diagonalization.
The self-consistent calculation is organized as a double loop, with an inner loop that keeps the exchange matrix fixed and an outer loop that updates it, and converges stably even for systems containing metals.
All of these are existing methods, but combining them, or incorporating them into an existing code, takes considerable effort.
This code was written from scratch by an agent, and no human has read the generated code.
Note that the development of electronic-structure codes by agents has also been reported elsewhere~\cite{Peintinger2026,Biryukov2026}.
As an application to HKMG gate stacks, we independently constructed, with reference to the 748-atom structure of Ref.~\cite{Khomyakov2021}, an Si$|$\sio{}$|$\hfo{}$|$TiN stack with the same number of atoms but a different atomic arrangement, and converged it in 3.99~h on a single V100 (32~GB) GPU (the previous study reports 9~h, estimated to be on CPUs).
A cell of 2,992 atoms, extended $2\times2$ in the plane, met the stopping criteria set for the density residual and the exchange update in 25 iterations and 74.0~min on eight H200 GPUs.

We verified the correctness of the implementation by comparing the HSE06 band gaps of 22 semiconductors and insulators with the values of four publicly available codes~\cite{LinP2020}.
For the 18 systems for which all five codes have values, the mean absolute percentage error of this work is 11.3\%, which is in the same range as 8.5--12.6\% for the other codes.
The mean absolute percentage error with respect to experiment is comparable to that of the reference codes.
We also verified the implementation by the agreement between the density-matrix solvers (comparison with dense diagonalization and with the external implementation libpexsi) and by the convergence with respect to the $k$-point mesh and the cutoff radius of the exchange kernel.
In addition, we measured the cost as a function of system size.
The build time of the exchange matrix grew as $N^{0.97}$.
The density-matrix time per iteration grew as $N^{2.3}$ for three-dimensional bulk, and the time per PEXSI evaluation at a fixed number of poles as $N^{2.8}$ for the in-plane extension (PBE, three points) of the quasi-two-dimensional HKMG stack; although this avoids the $\ord{N^3}$ of diagonalization, it has not reached the asymptotic form of selected inversion ($\ord{N^{1.5}}$ for quasi-two-dimensional systems) at this size. This form assumes nested dissection, whereas our ordering is RCM.\looseness=-1

The layer-resolved density of states, the band offsets between the layers, and the effective work function of the electrode can be examined from the self-consistent calculation and the post-convergence analysis of this 748-atom system.
However, we do not report quantitative values of the layer-resolved band offsets, for the reasons given in Sec.~\ref{sec:hkmg}. The offsets in Sec.~\ref{sec:prior} are shown only to assess the effect of separating the interfaces.
On the other hand, the qualitative features, the bending of the Si bands and the states in \hfo{}, are shared with those shown by the previous study~\cite{Khomyakov2021}.

\section{Methods}\label{sec:methods}
One iteration of the self-consistent calculation consists of the computation of the density matrix, the build of the exchange matrix, and the rest (assembly of the semilocal part of the Hamiltonian and mixing).
Section~\ref{sec:basis} describes the localized-basis formulation; Sec.~\ref{sec:pexsi} treats the density matrix that assumes no gap and costs less than diagonalization (conditions 1 and 2); Secs.~\ref{sec:exx}--\ref{sec:reduce} treat the exchange matrix whose build cost is proportional to the system size (condition 3).
Section~\ref{sec:setup} gives the computational details and Sec.~\ref{sec:dev} the development and verification methodology.\looseness=-1

\subsection{Kohn--Sham equations in a localized basis}\label{sec:basis}
Expanding the Kohn--Sham equations in a basis $\{\phi_a\}$ of atom-centered functions with finite support (the index $a$ stands for a pair of an atom and an orbital) gives the generalized eigenvalue problem
\begin{equation}
H c_n = \varepsilon_n S c_n, \qquad S_{ab}=\int \phi_a(\rvec)\phi_b(\rvec)\,d\rvec .
\label{eq:ks}
\end{equation}
Here $c_n$ is the vector of expansion coefficients of the $n$th Kohn--Sham state, $\varepsilon_n$ its eigenvalue, and $S$ the overlap matrix.
At a finite electronic temperature $T$, the density matrix $K$ is defined by weighting with the Fermi--Dirac distribution $f_\beta(x)=(1+e^{\beta x})^{-1}$, $\beta=1/\kB T$:
\begin{equation}
K = \sum_n f_\beta(\varepsilon_n-\mu)\, c_n c_n^{\mathsf T}.
\label{eq:K}
\end{equation}
Here $\mu$ is the chemical potential and $\kB$ the Boltzmann constant.
The self-consistent calculation reads only three quantities from $K$: the number of electrons $N_e$, the band energy $E_{\rm band}$, and the electron density $n(\rvec)$,
\begin{equation}
\begin{gathered}
N_e = 2\,\Tr[KS], \qquad E_{\rm band} = 2\,\Tr[KH],\\
n(\rvec) = 2\sum_{ab} K_{ab}\,\phi_a(\rvec)\phi_b(\rvec),
\end{gathered}
\label{eq:obs}
\end{equation}
and each of them uses only the elements $K_{ab}$ at the nonzero positions of $H$ and $S$.
With exact exchange, however, $X$ also needs elements of $K$ beyond the nonzero positions of $H$ and $S$ (Sec.~\ref{sec:exx}).
The factor 2 comes from spin-unpolarized occupation.
The basis function $\phi_a$ is centered at the atomic position $\Rvec_a$ and has a finite support of radius $r_{\rm c}$.
Matrix elements for which $|\Rvec_a-\Rvec_b|$ exceeds the sum of the support radii are therefore exactly zero, and $H$ and $S$ are sparse~\cite{Bowler2012}.
The input/output format and the convention for real spherical harmonics follow CONQUEST~\cite{Nakata2020}, and the convention for radial functions follows SIESTA~\cite{Soler2002}.
The basis was generated from ONCV pseudopotentials with the CONQUEST generator (Sec.~\ref{sec:setup}).\looseness=-1

\subsection{Density matrix by pole expansion and selected inversion (conditions 1 and 2)}\label{sec:pexsi}
The first half of this section (pole expansion and selected inversion) follows the standard formulation of PEXSI~\cite{Lin2009,Lin2013}; the second half (determination of the chemical potential and the GPU implementation) contains the choices made in this work.
For systems containing metals, linear-scaling methods that presuppose the idempotency of the density matrix cannot be used, and the cost of diagonalization grows as the cube of the basis size.
We therefore expand the Fermi--Dirac distribution of Eq.~\eqref{eq:K} in poles.
Discretizing the Cauchy integral formula with the resolvent $G(z)=(H-zS)^{-1}$ at $P$ points gives
\begin{equation}
\begin{split}
K &= -\frac{1}{2\pi i}\oint_{\mathcal C} f_\beta(z-\mu)\,(H-zS)^{-1}\,dz\\
&\simeq \sum_{l=1}^{P} \mathrm{Im}\bigl[\,w_l\,(H-z_lS)^{-1}\bigr] .
\end{split}
\label{eq:pole}
\end{equation}
Here $z_l = \mu + x_l$ are quadrature points in the complex plane (the $x_l$ do not depend on $\mu$), $w_l$ their weights, and $P$ the number of poles~\cite{Lin2009,Lin2013}.
The required number of poles grows only logarithmically with the ratio of the spectral width $\Delta E$ to the electronic temperature, $\log(\Delta E/\kB T)$, and we use an optimized pole table~\cite{Jia2017}.
For the three quantities of Eq.~\eqref{eq:obs}, only the elements of $(H-z_lS)^{-1}$ at the nonzero positions of $H$ and $S$ are needed, so the inverse need not be formed explicitly.
Selected inversion returns the elements at the nonzero positions of $L$, which include those of $H$ and $S$ plus the fill-in.
If $A=H-z_lS$ is factorized sparsely as $A=LDL^{\mathsf T}$, then for the set $\mathcal I_j$ of nonzero rows of column $j$ of $L$ below the diagonal ($i>j$),
\begin{equation}
\begin{gathered}
A^{-1}(\mathcal I_j, j) = -A^{-1}(\mathcal I_j,\mathcal I_j)\,L(\mathcal I_j,j),\\
A^{-1}(j,j) = D_{jj}^{-1} - L(\mathcal I_j,j)^{\mathsf T} A^{-1}(\mathcal I_j,j)
\end{gathered}
\label{eq:selinv}
\end{equation}
holds, where $L$ is unit lower triangular and $D$ diagonal.
Proceeding from the last column backwards yields the required elements without any truncation~\cite{Erisman1975,Lin2011}.
The chemical potential is fixed by solving $2\Tr[K(\mu)S]=N_e$ with Newton's method.
Because we solve on a single GPU, we do not adopt the scheme of evaluating several values of $\mu$ in parallel~\cite{Jia2017}; we use one Newton step as the basic procedure, together with a procedure that brackets the range of $\mu$ by the residual in the electron number~\cite{Lin2014}.
The factorization and selected inversion are bundled into supernodes by a multifrontal method~\cite{Liu1992}, and the treatment of each pole is carried out on a single GPU.
Apart from this, the factorization has a path with a single dense supernode and a path with sparse supernodes, and the implementation chooses among them automatically with a fill-ratio threshold of 80\% (Supplemental Sec.~S6).

The cost of the density matrix is set by the $LDL^{\mathsf T}$ factorization and selected inversion for each pole, and depends on the fill-in generated by the factorization.
With a nested-dissection ordering, this cost is $\ord{N}$ for quasi-one-dimensional systems, $\ord{N^{1.5}}$ for quasi-two-dimensional systems, and $\ord{N^{2}}$ for three-dimensional systems~\cite{Lin2011,Lin2013}.
The ordering on the standard path of this work is reverse Cuthill--McKee (RCM), so the theoretical exponents of nested dissection above do not directly apply to this implementation (Sec.~\ref{sec:scaling}).
A model of an interface elongated along the stacking direction corresponds to a quasi-one-dimensional system if the layers are thickened at a fixed in-plane cell, and to a quasi-two-dimensional system if the cell is extended in the plane.

The cost of dense diagonalization is $\ord{N^3}$.
In this work we did not use dense diagonalization for the self-consistent calculations of large systems; we used it only for evaluating the band gap after convergence, for plotting the layer-resolved local density of states, and for confirming the agreement between solvers.
The calculations for bulk unit cells and $k$ points were solved self-consistently by dense diagonalization because of the small basis dimension (Sec.~\ref{sec:setup}).\looseness=-1

\subsection{Exchange matrix without four-center integrals (condition 3)}\label{sec:exx}
HSE06~\cite{Heyd2003,Krukau2006} splits the Coulomb kernel into a short-range (SR) component $\mathrm{erfc}(\omega r)/r$ and a long-range (LR) component $\mathrm{erf}(\omega r)/r$, where $\omega$ is a screening parameter that sets the distance of the split, and treats only part of the SR component with exact exchange:
\begin{equation}
\begin{split}
\frac{1}{r} &= \underbrace{\frac{\mathrm{erfc}(\omega r)}{r}}_{v_\omega(r)} + \frac{\mathrm{erf}(\omega r)}{r},\\
E_{xc}^{\rm HSE06} &= a_x E_x^{\rm SR,exact} + (1-a_x) E_x^{\rm SR,PBE}\\
&\quad + E_x^{\rm LR,PBE} + E_c^{\rm PBE}.
\end{split}
\label{eq:hse}
\end{equation}
Here $\omega = 0.11\,\bohr^{-1}$ ($\bohr$ is the Bohr radius) and $a_x = 1/4$.
Through the density matrix, exact exchange requires the four-center integrals
\begin{equation}
\begin{split}
(ac|bd)_\omega = \iint &\phi_a(\rvec)\phi_c(\rvec)\, v_\omega(|\rvec-\rvec'|)\\
&\times\phi_b(\rvec')\phi_d(\rvec')\, d\rvec\, d\rvec' ,
\end{split}
\label{eq:eri}
\end{equation}
and the exchange matrix and energy can be written as $X_{ab} = \sum_{cd} K_{cd} (ac|bd)_\omega$, $E_X = -a_x \Tr[KX]$, and $H = H^{\rm sl}[n] - a_x X[K]$.
$H^{\rm sl}[n]$ is the Hamiltonian built from the terms other than exact exchange (the kinetic energy, the pseudopotential, the Hartree term, and the PBE parts of Eq.~\eqref{eq:hse}).
If the kernel is truncated in real space, the number of nonzero $(ac|bd)_\omega$ is proportional to the system size, but the prefactor is large: it reaches $10^9$ even for 64 Si atoms.
With the kernel truncated at $r_{\rm cut}$, Eq.~\eqref{eq:eri} is nonzero only if the two evaluation points are within $r_{\rm cut}$; by the triangle inequality, $|\Rvec_a-\Rvec_b|\le r_a+r_{\rm cut}+r_b$ and $|\Rvec_c-\Rvec_d|\le r_c+r_{\rm cut}+r_d$ ($r_a$ is the support radius of orbital $a$), so building $X$ needs elements of $K$ beyond the nonzero positions of $H$ and $S$.
This implementation restricts both $K$ and $X$ to the sparsity pattern of $H$ (a cutoff radius of $21.5\,a_0$ for the HKMG stack), so the exchange term does not change the sparse structure of $H$ and the elements from selected inversion are used as they are.
This is an approximation to the exchange term, and its convergence with respect to the cutoff radius must be checked separately from the exactness of selected inversion; we did not measure it, and care is needed for metals, where $K$ decays slowly (Sec.~\ref{sec:limits}).
We therefore exchange the order of the sum over $d$ and the $\rvec$ integral,
\begin{equation}
\begin{gathered}
\Omega_c(\rvec') = \sum_d K_{cd}\,\phi_d(\rvec'),\\
V_{ac}(\rvec') = \int v_\omega(|\rvec-\rvec'|)\,\phi_a(\rvec)\phi_c(\rvec)\,d\rvec,\\
X_{ab} = \sum_c \int V_{ac}(\rvec')\,\phi_b(\rvec')\,\Omega_c(\rvec')\,d\rvec' .
\end{gathered}
\label{eq:xreorder}
\end{equation}
The only expensive operation is then ``one screened Poisson solve for each pair $(a,c)$ whose supports overlap,'' and the number of these solves per atom is constant.
The number of pairs per atom is set by the support radius of the basis and the cost per pair by the size of the local box, and neither depends on the system size.
The build cost is therefore proportional to the number of atoms $N$.
This reordering is of the same type as the CRI of CONQUEST~\cite{Truflandier2011,Nakata2020}, and solving a Poisson equation for each pair of numerical atomic orbitals has also been used before~\cite{Shang2010}.
CRI contracts the pair density before solving the Poisson equation and therefore cannot exploit the symmetry $V_{ac}=V_{ca}$.
Equation~\eqref{eq:xreorder} solves for the raw pair density $\phi_a\phi_c$, so this symmetry halves the number of solves.
Exploiting the symmetry itself, however, appears in earlier work~\cite{Qin2020,Pouillon2026}.\looseness=-1

What differs in this work, among the above, is that the Poisson solve for each raw pair density is combined with a CRI-like construction that contracts with the density matrix on the grid, so that the exchange matrix is assembled without ever forming four-center integrals.
To the best of our knowledge, we found no prior example of this combination.\looseness=-1

$V_{ac}$ is solved by fast Fourier transforms in a cubic box of side $L_{\rm box} \ge 2r_{\rm c}^{\max} + 2r_{\rm cut}$ containing the support of the pair density, using the reciprocal-space kernel
\begin{equation}
\tilde v_\omega(\Gvec) = \frac{4\pi}{G^2}\Bigl(1-e^{-G^2/4\omega^2}\Bigr).
\label{eq:ktilde}
\end{equation}
What is actually used is the closed form of the truncated kernel, $F(G) = (4\pi/G)\int_0^{r_{\rm cut}} \mathrm{erfc}(\omega r) \sin(Gr)\, dr$ (and $F(0)=4\pi\int_0^{r_{\rm cut}} r\,\mathrm{erfc}(\omega r)\, dr$), which avoids the error of sampling the cusp of $1/r$ on the grid.
Equation~\eqref{eq:ktilde} is the limit $r_{\rm cut}\to\infty$.
Here $\Gvec$ is a reciprocal-lattice vector of the box, $r_{\rm c}^{\max}$ the largest support radius occurring in the system, and $r_{\rm cut}$ the radius at which the kernel is truncated in real space.
Because $v_\omega$ decays superexponentially, the error from setting the real-space kernel to zero beyond a finite $r_{\rm cut}$ can be controlled.
The procedure of constructing such a truncated kernel in a box is standard and goes back to Hockney~\cite{Hockney1965,Sundararaman2013}; for hybrid functionals it is also used in CP2K and elsewhere~\cite{Guidon2009}.
Solving the Poisson equation in a local box is itself common to implementations with localized bases~\cite{Genovese2006}.

\subsection{Speeding up a single exchange-matrix build (condition 3)}\label{sec:fast}
Because the box size is set by $r_{\rm cut}$, we split $v_\omega$ once more into a sharp short-range part and a smooth long-range part:
\begin{equation}
\frac{\mathrm{erfc}(\omega r)}{r} = \underbrace{\frac{\mathrm{erfc}(\sigma r)}{r}}_{\text{near}} + \underbrace{\frac{\mathrm{erf}(\sigma r)-\mathrm{erf}(\omega r)}{r}}_{\text{far}} .
\label{eq:split}
\end{equation}
Here $\sigma>\omega$ is a positive constant that sets the position of the split.
The near component is solved in small, fine boxes; the far component is band-limited by $e^{-G^2/4\sigma^2}$ and can be solved on a grid twice as coarse.
This separation is the Ewald separation applied once more to the screened kernel, and shares its idea with the analogous separation for truncated kernels~\cite{Sundararaman2013,Martyna1999} and with the treatment of the exchange term alone on a coarse grid~\cite{Hou2025}.
The interpolation distortion introduced by the round trip to the coarse grid is canceled in reciprocal space by dividing by the squared magnitude $|W(\Gvec)|^{2}$ of the Fourier coefficient $W(\Gvec)$ of the assignment function,
\begin{equation}
\tilde v_{\rm far}^{\rm corr}(\Gvec) = \frac{\tilde v_{\rm far}(\Gvec)}{|W(\Gvec)|^{2}} .
\label{eq:corr}
\end{equation}
$W(\Gvec)$ is the Fourier coefficient of the assignment function that transfers values from the fine grid to the coarse grid.
It has the same form as the influence function that particle-mesh Ewald methods use for charge assignment~\cite{Essmann1995,Ballenegger2012}.
The derivation is given in Supplemental Sec.~S9.\looseness=-1

The number of pairs to be solved is pruned with two upper bounds.
One is the Cauchy--Schwarz bound $|(ac|bd)_\omega| \le (ac|ac)_\omega^{1/2}\,(bd|bd)_\omega^{1/2}$~\cite{Haser1989}.
The other is a bound that also uses the magnitude of the density matrix~\cite{Ochsenfeld1998}.
Both are rigorous upper bounds, and the error from truncation is controlled by the thresholds.
In practice it is the latter that drops pairs; the former, through the bound from the diagonal elements, does not drop a single pair with this basis and these thresholds.
At the first build there is no density matrix yet, so a bound estimated from overlap integrals is used as the seed~\cite{Kuhne2020}.
The FFTs of the boxes for the individual pairs are executed together on the GPU, and the grid representation of $\phi$, the list of pairs, and the screening tables are kept resident on the device.\looseness=-1

\subsection{Reducing the number of exchange-matrix builds (condition 3)}\label{sec:reduce}
Because $X$ is linear in $K$, only the difference from the previous density matrix needs to be built:
\begin{equation}
X[K+\Delta K] = X[K] + X[\Delta K] .
\label{eq:incr}
\end{equation}
As convergence is approached $\Delta K$ becomes small, and atoms below a threshold can be skipped.
This is the same technique as the incremental Fock build of direct SCF~\cite{Almlof1982,Haser1989,Schwegler1997}.
In addition, we use a double loop consisting of inner iterations, which converge only the density with $X$ held fixed, and outer iterations, which rebuild $X$.
With $X$ fixed, the Hamiltonian is a function of the density alone, and ordinary charge mixing can be used as it is~\cite{Lin2016}.
Each time $X$ is rebuilt, the mixing history is reset.
Pulay mixing determines its coefficients on the premise that all retained residuals arise from the same mapping; updating $X$ changes the density-to-density mapping itself, so the old residuals carry information about a different problem.
Existing codes (Quantum ESPRESSO, CP2K, ABACUS) also reset the mixing history in the outer iteration (the implementation details differ)~\cite{Giannozzi2017,Kuhne2020,LinP2021}.
Note that the incremental build and the double loop reduce the number of builds and the number of pairs solved per build, but do not change the proportionality of the build cost to the system size (Sec.~\ref{sec:exx}).

\subsection{Computational details}\label{sec:setup}
\textit{Functional and pseudopotentials.}
We used HSE06 for exchange and correlation.
The screening parameter of Eq.~\eqref{eq:hse} is $\omega=0.11\,\bohr^{-1}$ and the exact-exchange mixing fraction is $a_x=1/4$; the semilocal part uses the libxc implementation~\cite{Lehtola2018} (the GPU path is a port to CUDA of the corresponding routines of libxc 5.2.3).
Pseudopotentials are norm-conserving ONCV~\cite{Hamann2013}, and the atomic-orbital basis was generated with the CONQUEST generator.
The default basis size is SZP; comparisons with double-zeta plus polarization (DZP) were also made.
For the HKMG stack, SZP has 7,652 basis functions and DZP has 11,100.\looseness=-1

\textit{Grid and exchange-matrix settings.}
The spacing of the integration grid was set to the value corresponding to an effective plane-wave cutoff of 50~Ha.
For the HKMG stack it is $0.285\,\bohr$, with $72\times72\times720$ grid points.
The exchange-kernel truncation radius $r_{\rm cut}$ was $20\,\bohr$ for the stack and $12\,\bohr$ for bulk semiconductors.
For the split of Eq.~\eqref{eq:split}, we used $\sigma = 0.35\,\bohr^{-1}$ for the stack and solved the far component on a grid twice as coarse.
For bulk we used $\sigma = 1.2\,\bohr^{-1}$ and applied no coarsening.
In the reduced-cost setting, the grid spacing used to evaluate the exchange term is 1.5 times that of the integration grid, and $\sigma$ is chosen automatically.
The policy of treating only the exchange term on a coarse grid also exists in an existing implementation~\cite{Giannozzi2017}.
Overlap integrals were used for the preliminary screening of orbital pairs.
For the 748-atom reference run and the 2,992-atom H200 run, the threshold of the Schwarz bound (\texttt{EXX.SchwarzThreshold}) is $10^{-6}$ and that of the pruning that uses the density matrix (\texttt{EXX.PruneThreshold}) is $10^{-5}$~Ha; the two are distinct.

\textit{Self-consistent calculation.}
The implementation has convergence criteria on the residual of the electron density, the change in the density matrix, the change in the Hamiltonian, and the change under the outer update of the exchange matrix.
We distinguish which criteria were enabled in each run.
The 748-atom reference run terminated on the density-residual and exchange outer-update criteria, and we do not retroactively apply the default criteria on the changes in the density matrix and Hamiltonian that were added later.
The 2,992-atom run on H200 likewise did not include the changes in the density matrix and Hamiltonian among its stopping criteria (Sec.~\ref{sec:hkmg}).
The threshold on the electron-density residual is $10^{-6}$ for the stack and $10^{-7}$ for the bulk $k$-point calculations.
In the later implementation the defaults are $10^{-4}$ for the change in the density matrix and 1~meV for the change in the Hamiltonian.
Because the exchange matrix is rebuilt at every outer iteration and the mixing history is reset each time, the Hamiltonian in this scheme keeps oscillating with an amplitude of about 1~meV and does not fall below the default threshold.
The density residual had dropped two orders of magnitude below its threshold, and an oscillation of 1~meV is sufficiently small compared with the order of the gaps reported in this paper.
Mixing is Pulay mixing~\cite{Pulay1980} with Kerker preconditioning~\cite{Kerker1981}, which multiplies the component of the residual at wave number $G$ by $G^2/(G^2+q_0^2)$, with $q_0 = 0.1\,\bohr^{-1}$, a linear-mixing coefficient of 0.2, a metric weight of 1, and a history of 8 iterations.
The exchange matrix was introduced after 3 iterations (from the 4th iteration).
For the stack, the upper limit on inner iterations is 6, the mixing history is reset at each outer update, and the incremental build is enabled.
For bulk, no inner iterations were performed and the exchange matrix was rebuilt at every iteration.\looseness=-1

\textit{Density matrix.}
The electronic temperature of PEXSI is $\kB T = 0.001$~Ha (about 316~K) and the number of poles is 30.
The positions and weights of the poles use the table distributed with the PEXSI implementation~\cite{Jia2017} (we used a copy redistributed under the three-clause BSD license); the pole-expansion errors reported for the 748-atom reference run are $8\times10^{-9}$ in the density and $2\times10^{-9}$ in the energy (Supplemental Sec.~S8).
In single-GPU runs the factorization and the selected inversion were executed on the same GPU.
The 2,992-atom run on H200 used 8 MPI ranks, with one GPU assigned to each rank.
For visualizing the electronic states and evaluating the band gap, we used the result of diagonalizing the converged $(H,S)$ densely once.
This post-processing was not performed for the 2,992-atom system on H200.

\textit{$k$ points and local density of states.}
For periodic systems, the matrices resolved by image $\mathbf T$ in real space are Bloch-summed to form the $k$-space matrices:
\begin{equation}
\begin{gathered}
H(\kvec) = \sum_{\mathbf T} e^{i\kvec\cdot\mathbf T} H(\mathbf T),\\
K(\kvec) = \sum_n f_{n\kvec}\,c_{n\kvec}c_{n\kvec}^{\dagger},\\
K(\mathbf T) = \sum_{\kvec} w_{\kvec}\,\mathrm{Re}\bigl[e^{-i\kvec\cdot\mathbf T} K(\kvec)\bigr] .
\end{gathered}
\label{eq:bloch}
\end{equation}
Here $\mathbf T$ is the translation vector of a periodic image and $w_{\kvec}$ the weight of the $k$ point.
The exchange matrix evaluates Eq.~\eqref{eq:xreorder} as it stands over the real-space images, and the resulting $X(\mathbf T)$ is added to $H(\mathbf T)$ before the Bloch sum.
The build cost of the exchange matrix therefore does not depend on the number of $k$ points.
Because HSE06 uses a screened kernel, the treatment of the divergence as the wave-vector difference tends to zero, which is required for unscreened hybrid functionals, is unnecessary~\cite{Gygi1986}.\looseness=-1

For the layer-resolved local density of states, we define the in-plane-integrated density of the state $\psi_{n\kvec}$ at $k$ point $\kvec$ and band $n$ as
\begin{equation}
\rho_{n\kvec}(z) = \int_{A} \bigl|\psi_{n\kvec}(x,y,z)\bigr|^{2}\,dx\,dy ,
\label{eq:rho}
\end{equation}
where $A$ is the in-plane cross-sectional area of the cell.
Broadening in energy and summing gives
\begin{equation}
\begin{gathered}
\mathrm{LDOS}(z,E) = \frac{1}{A}\sum_{\kvec} w_{\kvec} \sum_{n} \rho_{n\kvec}(z)\, g\bigl(E-\varepsilon_{n\kvec}\bigr),\\
g(x)=\frac{1}{\sigma_E\sqrt{2\pi}}\,e^{-x^{2}/2\sigma_E^{2}} .
\end{gathered}
\label{eq:ldos}
\end{equation}
Here $\sigma_E$ is the standard deviation of the broadening, and $w_{\kvec}$ are the same $k$-point weights as in Eq.~\eqref{eq:bloch}, normalized to $\sum_{\kvec} w_{\kvec}=1$.
$\sigma_E$ and the upper limit of the color scale are plotting choices, not physical quantities, so their values are given in the figure caption.

\textit{Structure.}
The base HKMG stack has 748 atoms (Si$_{192}$O$_{116}$Hf$_{48}$N$_{192}$Ti$_{192}$H$_8$) and was placed in an orthorhombic cell of $20.503528\times20.503528\times205.035280\,\bohr$ (the $z$ direction is ten times the in-plane length), with $z$ as the stacking direction.
For bulk semiconductors we used cubic unit cells of 8 atoms with $\Gamma$-centered $6^3$ and $8^3$ meshes, and the density matrix was obtained by dense diagonalization.
The self-consistent calculations of the stack were done at the $\Gamma$ point only; an in-plane $4\times4\times1$ mesh (12 irreducible points) was used only for the final diagonalization that yields the layer-resolved local density of states of the 748-atom system.
The broadening in Eq.~\eqref{eq:ldos} is $\sigma_E=0.05$~eV.

\textit{Hardware.}
One NVIDIA Tesla V100 (32~GB) was used for the HKMG $1\times1$ stack.
For the $2\times2$ stack we used eight H200 GPUs on one ABCI node, with 8 MPI ranks, one GPU assigned to each, and 12 OpenMP threads per rank.
The comparison of density-matrix solvers used one NVIDIA A30 (24~GB) and 8 cores of an Intel Xeon Platinum 8380.\looseness=-1

The implementation has the following limitations.
Forces and stresses can be computed with semilocal functionals, but the derivative of the exchange matrix with respect to the atomic positions is not implemented, so requests for them with hybrid functionals are rejected at input.
All structures in this work were therefore supplied externally.
The cell is limited to orthorhombic.
Because the local exchange box is cubic, the spacing of the integration grid must be the same along the three axes; the number of grid points is chosen per axis to make them equal.
The remaining variation is tolerated up to 1\% in relative terms, which corresponds to a bias of about 10~meV in the gap.

\subsection{Development and verification methodology}\label{sec:dev}
The implementation was carried out by an agent based on a large language model (Claude Opus 5 and Claude Fable 5.1; the initial development ran from 10 August to 15 September 2026); the authors provided the choice of methods, the systems to be computed, the acceptance criteria, and the decisions to stop.
During development, we always instructed the agent that the calculation conditions and algorithms must not be overly tailored to particular verification materials.
Without such an instruction, non-general speedups can be introduced, such as omitting the computation of Hamiltonian elements by exploiting translational symmetry.
To detect errors, we combined unit tests; confirmation that the tests fail when a convention is deliberately violated; the requirement that results agree bit for bit before and after a refactoring; agreement between solver paths; comparison with other codes; registration of decision thresholds before the calculation; independent audits by sessions separate from the one that implemented the code; and checks that refuse to run a calculation when an inconsistency is detected at run time.
The errors that each verification actually detected are given in Sec.~\ref{sec:verif}, and a list of the verifications and a summary of the errors detected in Supplemental Sec.~S10.
These are verifications intended to catch errors in the generated code; checks of numerical convergence are given in Sec.~\ref{sec:gap} and Supplemental Secs.~S3 and S4.
The course of development is given in Supplemental Sec.~S12.

\section{Results}\label{sec:results}
\subsection{Band gaps of bulk semiconductors and insulators}\label{sec:gap}
\begin{figure*}[t]
\includegraphics[width=\textwidth]{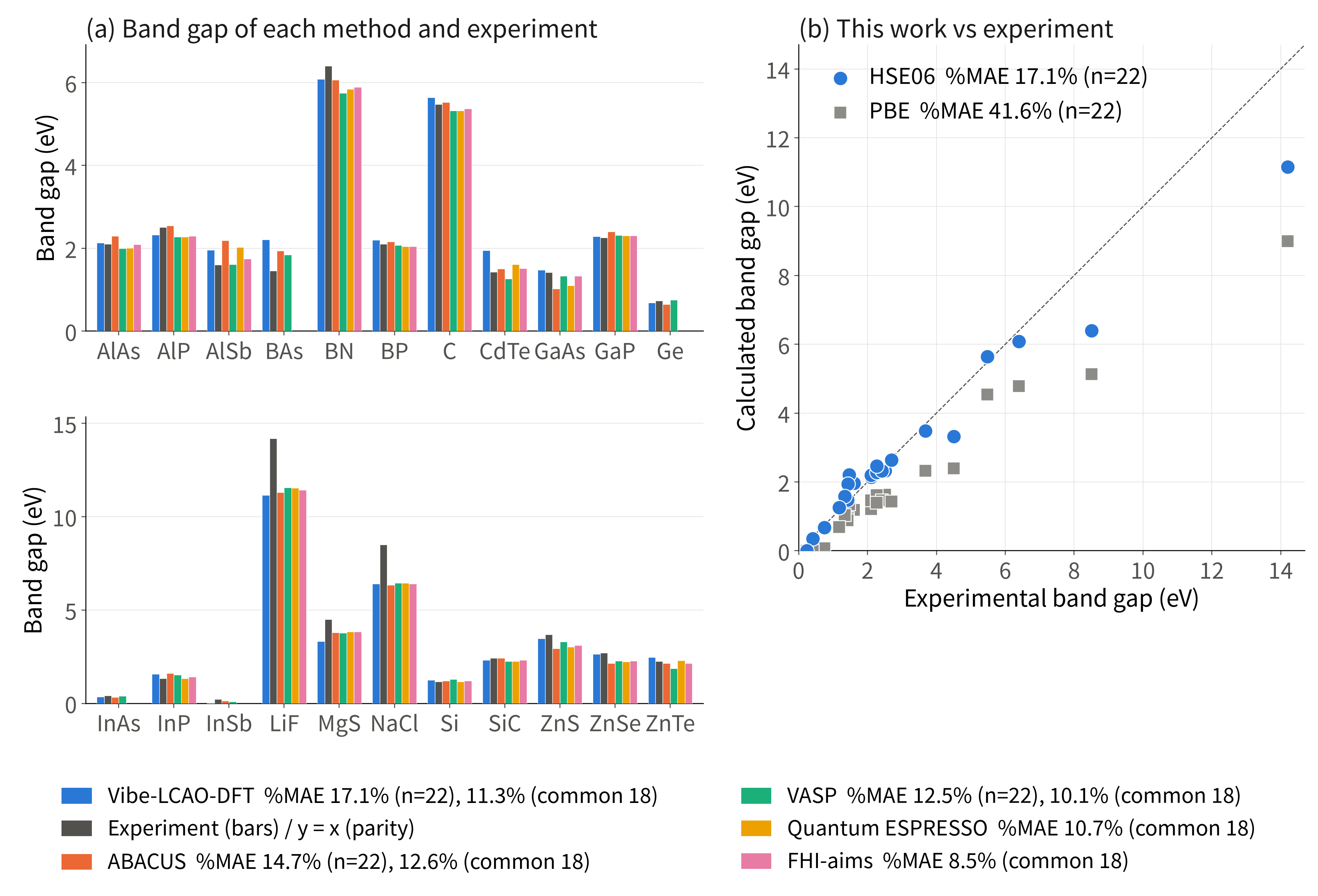}
\caption{HSE06 band gaps of 22 bulk semiconductors and insulators.
(a) Values for each system from this work, experiment, and four codes taken from the published comparison table; the sources of the reference values differ between the 18 common systems and the remaining four (BAs, Ge, InAs, and InSb), as given in Supplemental Sec.~S2 and Table~S3. The systems are arranged alphabetically in two rows (first half and second half), and the vertical axis is taken separately for each row. The layout follows the figure of the ABACUS semiconductor benchmark.
(b) Calculated values of this work plotted against experiment. In addition to HSE06 (circles), values with the functional alone replaced by PBE for the same unit cell, $k$ points, and basis are shown (squares). The whole range including LiF (experiment 14.2~eV) is shown. The dashed line is $y=x$. The PBE values for each system are given in Supplemental Sec.~S2 (Fig.~S1). \%MAE is the mean absolute percentage error against experiment; the legend gives the number of systems for each series and the value for the 18 systems common to the five codes.}
\label{fig:gap}
\end{figure*}
To check the correctness of the implementation, we calculated the band gaps of 22 bulk semiconductors and insulators with HSE06 and compared them with the experimental values and with the values of other codes in the comparison table of the ABACUS semiconductor benchmark~\cite{LinP2020} (Fig.~\ref{fig:gap}).
The structures are cubic conventional cells, the $k$ points a $\Gamma$-centered $8\times8\times8$ mesh, and the basis SZP; the gap was obtained from the eigenvalues on the mesh as the difference between the minimum of the unoccupied states and the maximum of the occupied states.
The values of the other codes were not computed in this work; for the four systems BAs, Ge, InAs, and InSb they are the VASP values from the Materials Project.
Values and conditions for each system are given in Supplemental Sec.~S2.\looseness=-1

For comparison we also calculated the same 22 systems with PBE.
The unit cell, $k$-point mesh, basis, pseudopotential, integration grid, and the way of reading off the gap are the same as for HSE06; only the functional is changed.
The mean absolute percentage error against experiment (\%MAE), defined for each series as the mean over the systems of $100\,|E_{\rm g}^{\rm calc}-E_{\rm g}^{\rm expt}|/E_{\rm g}^{\rm expt}$, is 41.6\% for PBE and 17.1\% for HSE06 (Fig.~\ref{fig:gap}(b)), and the PBE gap is smaller than the HSE06 gap in 21 of the 22 systems.
The remaining one, InSb, has a gap of nearly 0~eV in both functionals.
The PBE values for each system and their comparison with the PBE values of the Materials Project are given in Supplemental Sec.~S2 (Fig.~S1).

The mean absolute error against experiment is 0.457~eV for this work, within the range of 0.415--0.487~eV for the four reference codes.
Most of the error comes from the three ionic insulators LiF, NaCl, and MgS, for which all five codes fall 0.7--3.1~eV below experiment.
This shortfall is common to all five codes, which suggests a property of the HSE06 functional, but we have not separated the contributions of the basis and the pseudopotentials (values without these three systems: Supplemental Sec.~S2).
The \%MAE against experiment is 17.1\% for this work, 14.7\% for ABACUS, and 12.5\% for VASP.
It weighs heavily on systems with small gaps, and the two systems InSb (experiment 0.23~eV, 99\%) and BAs (51\%) account for 40\% of the total for this work.
For the 18 systems for which all five codes have values, the figures are 11.3\% for this work and 8.5--12.6\% for the other four codes.

On a system-by-system basis, however, our value falls outside the range between the minimum and maximum of the reference codes in 13 of the 22 systems.
The deviations exceeding 0.25~eV are ZnSe ($+0.36$~eV), CdTe ($+0.34$~eV), BAs ($+0.27$~eV), and MgS ($-0.45$~eV).
The Zn and Cd compounds all come out larger than the reference values, and since the four reference codes lie on the same side, the cause of the difference lies on our side.
The candidates are the incompleteness of the SZP basis and the pseudopotentials, but we have not separated them.\looseness=-1

The convergence with respect to the $k$-point mesh ($6^3$ and $8^3$) and the exchange-kernel truncation radius is shown in Supplemental Secs.~S3 and S4.
This verification does not guarantee complete convergence with respect to the grid and basis.
For the individual deviations, including the Zn and Cd compounds, MgS, and InSb, the contributions of the basis, the pseudopotential, and the functional have not been separated.\looseness=-1

\subsection{Scaling of the computational cost}\label{sec:scaling}
\begin{figure}[t]
\includegraphics[width=\columnwidth]{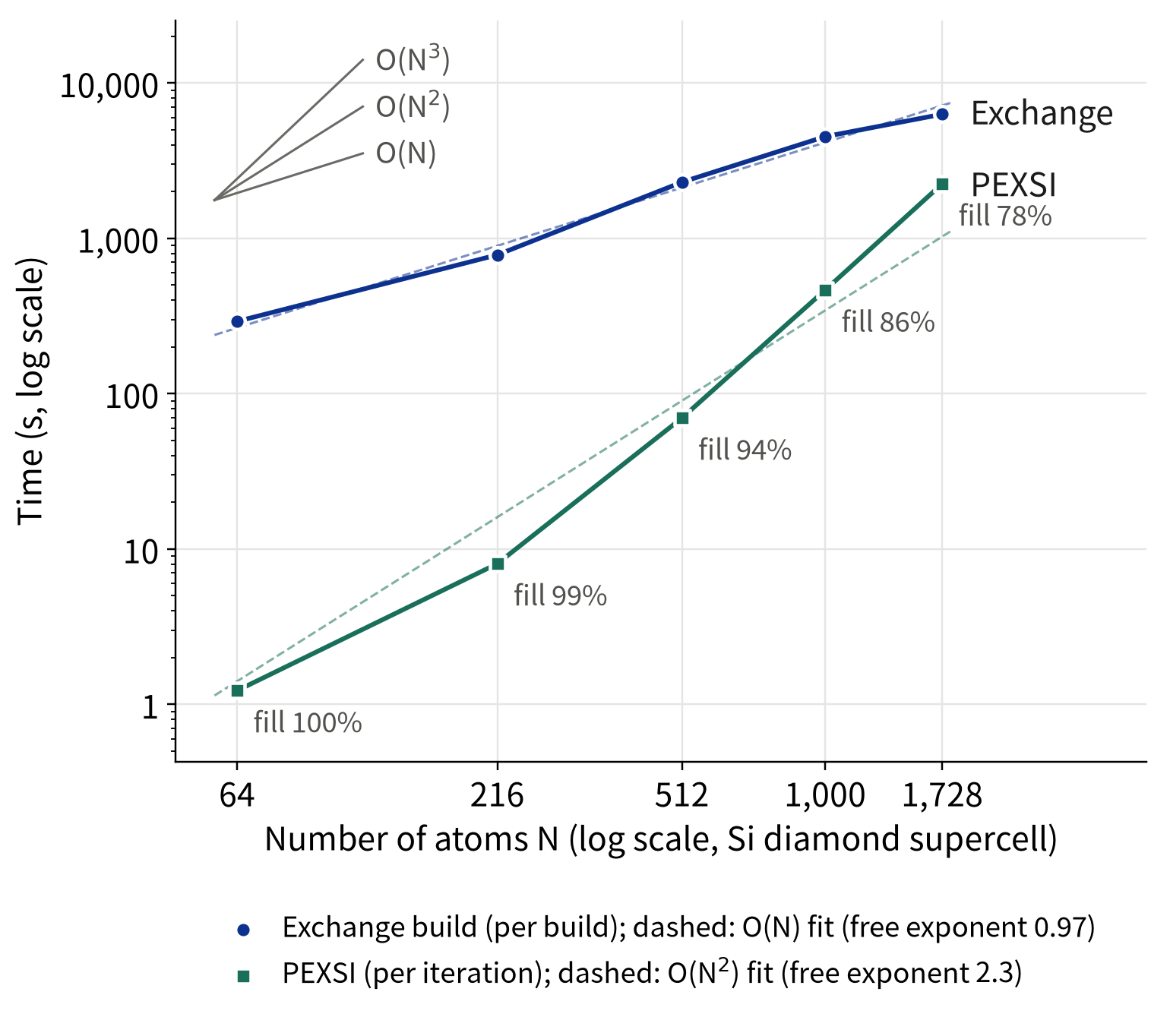}
\caption{Time versus system size (log--log). Cubic supercells of diamond-structure Si, HSE06, SZP, one A30, five points (64, 216, 512, 1,000, and 1,728 atoms). The exchange-matrix build is per build (the average of the second and later builds, to exclude the extra cost of the first), and PEXSI is per iteration. The dashed lines are fits with the slope fixed and only the prefactor fitted by least squares: $\ord{N}$ for the exchange matrix and $\ord{N^2}$ for PEXSI. The legend adds the values fitted with the exponent also free. The three lines at upper left are guides for the slopes $\ord{N}$, $\ord{N^2}$, and $\ord{N^3}$. The number attached to each PEXSI point is the fraction of nonzeros in the lower triangle of the factor $L$. This series uses an electronic temperature of 0.01~Ha and 80 poles, different from the settings in Sec.~\ref{sec:setup}.}
\label{fig:scaling}
\end{figure}

We measured how the cost of the exchange-matrix build and of the density-matrix computation scales with system size on one NVIDIA A30 (24~GB) (Fig.~\ref{fig:scaling}).
The systems are cubic supercells of diamond-structure Si with five sizes: 64, 216, 512, 1,000, and 1,728 atoms.
The functional is HSE06, the basis single-zeta plus polarization, the grid cutoff 50~Ha, the exchange-kernel truncation radius $12\,\bohr$, and the density matrix an 80-pole expansion, all solved at the $\Gamma$ point.
For each system we ran the self-consistent calculation for only 5 iterations and took the time per iteration separately for the exchange-matrix build and the density matrix.
The exponents with respect to the number of atoms were obtained by least squares.\looseness=-1

The build of the exchange matrix grows as $N^{0.97}$, almost proportionally to the number of atoms as estimated in Sec.~\ref{sec:exx}.
The density matrix grows as $N^{2.3}$, and the slope steepens for larger systems (1.95 from 64 to 512 atoms, 2.83 from 512 to 1,000 atoms, and 2.88 from 1,000 to 1,728 atoms).
The fraction of nonzeros in the lower triangle of the factor $L$ falls only from 100\% for 64 atoms to 78\% for 1,728 atoms, so for three-dimensional systems the factorization is still close to a dense matrix at this size.
The asymptotic cost $\ord{N^2}$ of selected inversion appears only for larger systems, and for three-dimensional systems the advantage of the low-order scaling of the density matrix is small at this size.

The same trend holds for a quasi-two-dimensional series that contains metal.
For three points obtained by extending the cross section of the HKMG stack of Sec.~\ref{sec:hkmg} in the plane (748, 1,496, and 2,992 atoms), the time per PEXSI evaluation at a fixed number of poles grew as $N^{2.8}$ (local slopes 2.66 and 2.95).
The number of nonzeros of $L$ grows as $N^{2.00}$, and the nonzero fraction does not fall either (29.0\%, 28.8\%, and 28.8\%).
That the number of nonzeros grows as the square while the time grows as the 2.8th power is because the computation is done as dense blocks of supernodes, so the sparsity is not reflected in the time.
The asymptotic cost of selected inversion, $\ord{N}$ for quasi-one-dimensional, $\ord{N^{1.5}}$ for quasi-two-dimensional, and $\ord{N^2}$ for three-dimensional systems, is derived assuming reordering by nested dissection~\cite{Lin2013}, but the same paper also states that for quasi-two-dimensional and three-dimensional systems the number of atoms needed to enter the asymptotic form is larger.
In our implementation, the nested-dissection ordering gives a larger nonzero fraction of the Cholesky factor (42.5\% for 748 atoms and 43.8\% for 1,496 atoms), and at 2,992 atoms it did not complete because of insufficient memory.
This quasi-two-dimensional series measures the cost of the density-matrix evaluation at a fixed number of poles with PBE; it is not the size dependence of the total SCF time of HSE06.
It should also be distinguished from the full SCF run on eight H200 GPUs (Sec.~\ref{sec:hkmg}).

As a guide to speed, we quote measurements in the Supplemental Material.
For the exchange-matrix build of 64 Si atoms, adding one V100 to 8 CPU cores makes it 21.1 times faster (from 3,395~s to 161~s) (Supplemental Sec.~S5).
The density matrix is 86.7 times faster than the external implementation libpexsi on one rank, and 11.7 times faster on eight ranks, for 1,728 atoms with the same $H$, $S$, and $\mu$ (Supplemental Sec.~S6).
Both are comparisons between the side that uses a GPU and the side that uses CPUs only, and include the difference in devices.\looseness=-1

\subsection{Application: HKMG gate stack}\label{sec:hkmg}
\begin{figure}[t]
\noindent\textbf{(a)}\\[-0.1em]
\includegraphics[width=\columnwidth]{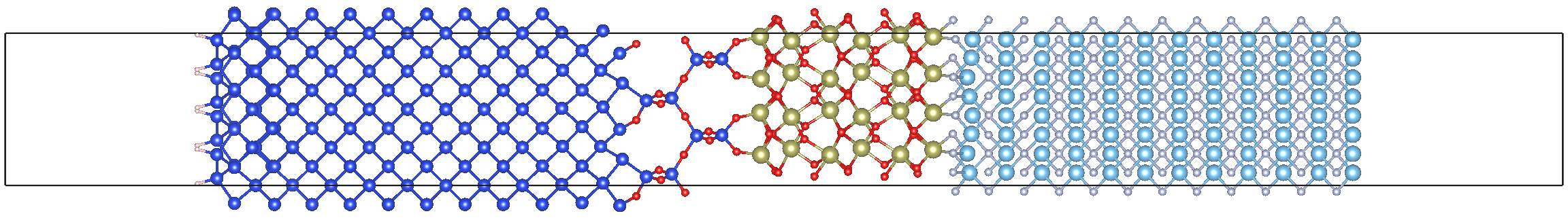}\\[0.5em]
\noindent\textbf{(b)}\\[-0.1em]
\includegraphics[width=\columnwidth]{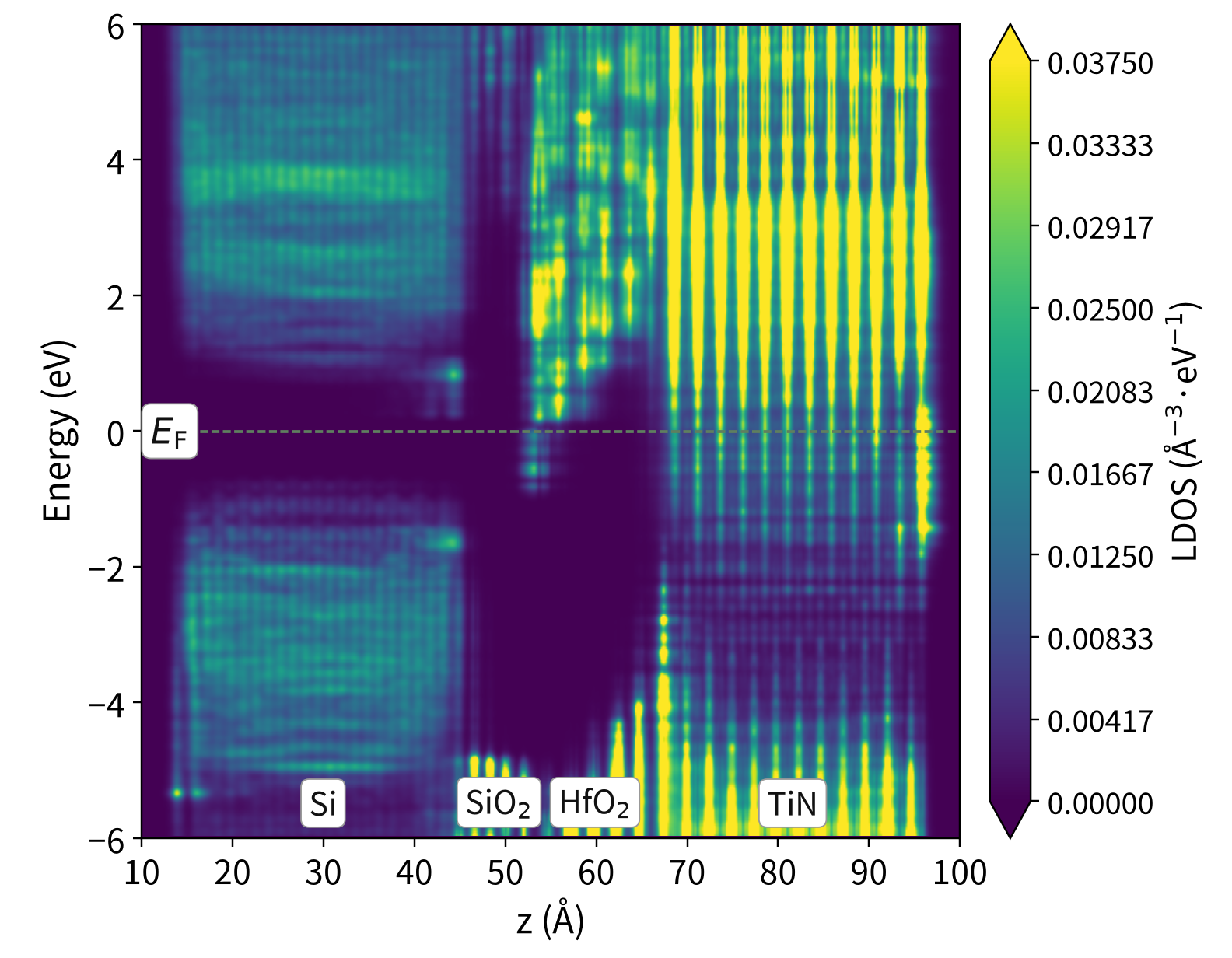}
\caption{(a) Atomic structure of the HKMG stack (748 atoms). The stacking direction $z$ is horizontal, and Si, \sio{}, \hfo{}, and TiN are arranged from the left. The Si surface at the left end is terminated with hydrogen. The black lines are the computational cell. Drawn with VESTA~\cite{Momma2011}. (b) Layer-resolved local density of states of the HKMG stack. The horizontal axis is the position along the stacking direction, and the vertical axis the energy with the Fermi level as the origin. The 12 irreducible $k$ points of the in-plane $4\times4\times1$ mesh were summed with their zone weights and broadened with a Gaussian of standard deviation 0.05~eV. The color map (viridis), the scale (linear, $0$--$0.0375$~\AA$^{-3}$\,eV$^{-1}$, with values outside the range taking the end colors), and the range of the vertical axis follow the figure of Ref.~\cite{Khomyakov2021}.}
\label{fig:hkmg}
\end{figure}

As an application that demands all three conditions, with reference to Ref.~\cite{Khomyakov2021}, we built a 748-atom Si$|$\sio{}$|$\hfo{}$|$TiN stack (Si$_{192}$O$_{116}$Hf$_{48}$N$_{192}$Ti$_{192}$H$_8$, Fig.~\ref{fig:hkmg}(a)) and calculated it with \code{}.
The functional is HSE06, the basis SZP, the density matrix is obtained with PEXSI, and the self-consistent calculation was done at the $\Gamma$ point.\looseness=-1

The self-consistent calculation of a metal-containing slab does not converge with the default mixing (no Kerker preconditioning, a linear-mixing coefficient of 0.5, a metric weight of 0, and a Pulay history of 8 iterations).
For this 748-atom stack we used, in addition to Kerker preconditioning, a combination in which the mixing coefficient is lowered from 0.5 to 0.2, the metric weight is set to 1, and the Pulay history is 8 iterations.
We also allowed up to 6 inner iterations with the exchange matrix fixed, and reset the mixing history each time the exchange matrix was rebuilt.
With these, the calculation converged in 32 iterations, with 7 exchange-matrix builds.
A control in which the mixing settings were changed together, and the residual history, are given in Supplemental Sec.~S1.
This is not an experiment that separates the contribution of each setting on this stack.\looseness=-1

We diagonalized the converged $H$ and $S$ densely at each in-plane $k$ point and superimposed the in-plane average of each eigenstate with a broadening of 0.05~eV in energy (Fig.~\ref{fig:hkmg}(b)).
This diagonalization is done only once after convergence.
The in-plane mesh is $4\times4\times1$, giving 12 irreducible $k$ points by time-reversal symmetry, and 30,405 states fall in a window of $\pm8$~eV around the Fermi level.
Gaps open in Si, \sio{}, and \hfo{}, and TiN is metallic.
The Si conduction-band edge bends toward the interface, and states near the Fermi level appear in the gap of \hfo{}.
The bending of the Si bands is qualitatively the same as the feature reported in Ref.~\cite{Khomyakov2021}.
The appearance of states near the Fermi level in \hfo{} also qualitatively resembles the metal-induced states of the same paper, but we have not investigated their origin.

The states in the gap of \hfo{} are not distributed uniformly along the stacking direction.
When the weight of the states within a window of $\pm1$~eV around the Fermi level (defined below) is tallied every 2~\AA{} along the stacking direction, it decreases monotonically from the side in contact with \sio{}, reaches its minimum at $z=62.5$~\AA, and from there increases threefold again toward the TiN interface.
Dividing the \hfo{} layer into three equal parts and comparing the two end sections, the weight on the \sio{} side is about 11 times that on the TiN side (about 17 times if divided at the minimum point, so the ratio depends on how it is divided).
The tendency for the \sio{} side to be larger does not change with $\Gamma$-point-only, in-plane $2\times2\times1$, or in-plane $4\times4\times1$ sampling (the ratios for the three-way division are 9.7, 10.4, and 10.8, respectively).
These states probably depend on the atomic structure of \hfo{}, but we have not investigated the relation to the structure.\looseness=-1

The effect of the sampling itself appears in the Si layer.
The weight in the same window in the Si layer is 15.58 for $\Gamma$ only, 7.64 for $2\times2\times1$, and 6.26 for $4\times4\times1$.
Sampling with the $\Gamma$ point only places states near the Fermi level that do not exist in Si.
In the TiN layer, conversely, it increases as 103.3, 112.7, and 114.0.
The sum of the weights over the whole cell is 152.00 for $\Gamma$ only and 154.25 for both $2\times2\times1$ and $4\times4\times1$, so it is converged at in-plane $2\times2\times1$.
Here the weight is $\sum_{\kvec} w_{\kvec}\sum_n\int_a^b\rho_{n\kvec}(z)\,dz$ taken over the states within the window, and it is dimensionless.\looseness=-1

\begin{figure}[t]
\includegraphics[width=\columnwidth]{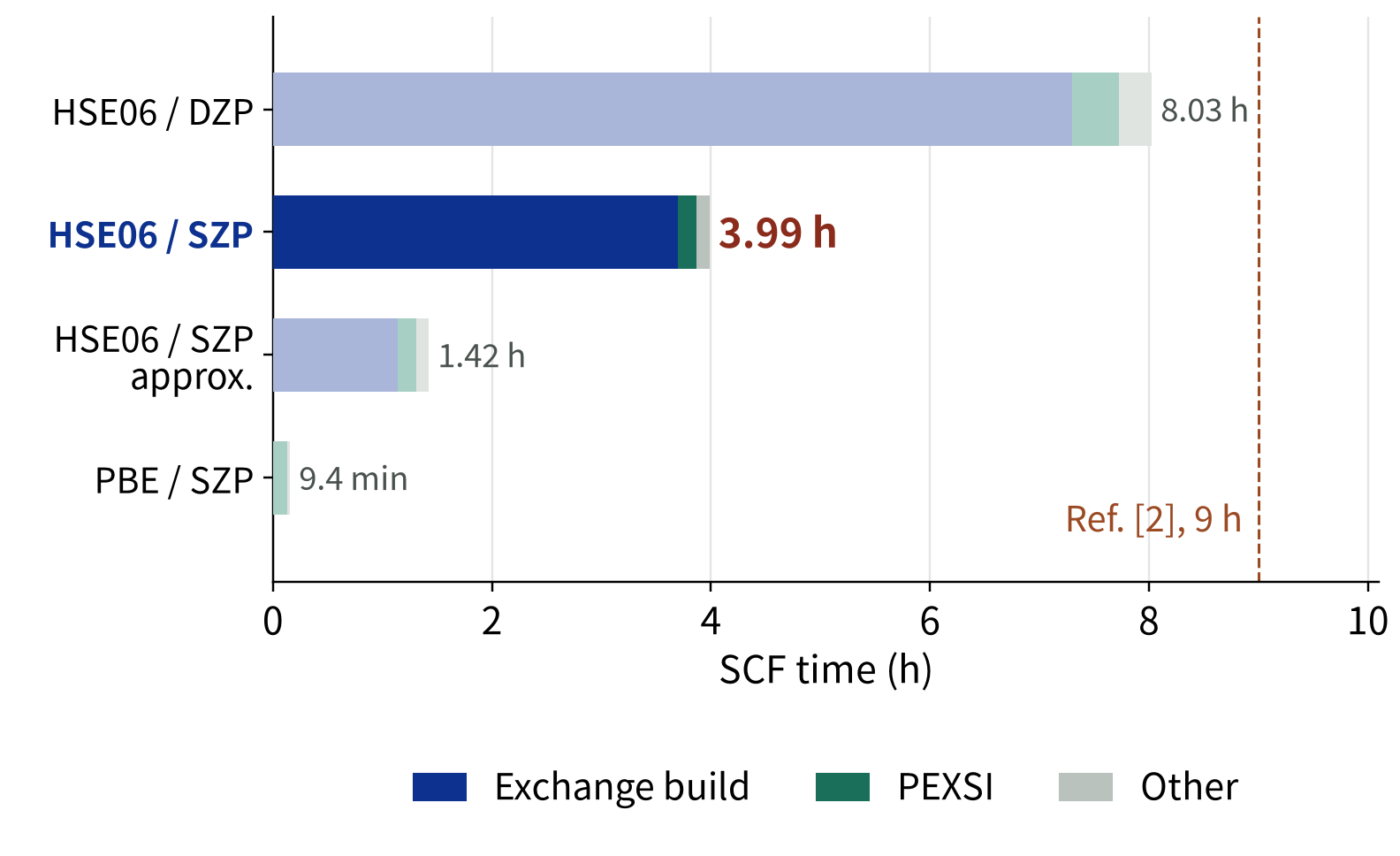}
\caption{Computation time of the HKMG stack. The four conditions of this work (one V100) are placed beside the 9~h reported by the previous study~\cite{Khomyakov2021} (estimated to be on CPUs; basis SZP; the same number of atoms but a different atomic arrangement).}
\label{fig:timing}
\end{figure}

The computation times for the 748 atoms on one V100 and the 2,992 atoms on eight H200 GPUs are summarized in Table~\ref{tab:time}.
Figure~\ref{fig:timing} places the four conditions for 748 atoms on one V100 beside the 9~h reported in Ref.~\cite{Khomyakov2021}.
The breakdown for the V100 is as follows.
For our calculations, the breakdown into exchange-matrix build, density matrix, and other is also shown.
What is shown is the time required for the self-consistent calculation, excluding the initial setup of about 50~s and the post-convergence diagonalization and output of states.
The exchange-matrix build accounts for 92.8\% of the time (13,310~s for 7 builds), the PEXSI pole-sum evaluation for 4.4\% (625~s in total for 166 evaluations over 32 iterations), and the rest for 2.9\% (414~s).
The ``rest'' in this breakdown also contains the symbolic factorization, updates, and matrix folding of PEXSI.
The time of the entire PEXSI path was 649~s.
It was 3.99~h with the SZP basis, 1.42~h in a setting with reduced computation within the range where the peak positions of the density of states agree to within 0.05~eV, and 8.03~h with the DZP basis (for reference: 9.4~min with PBE and the SZP basis).\looseness=-1

The $2\times2$ stack, solved on eight H200 GPUs, has 2,992 atoms, 30,608 orbitals (SZP) and 21,248 electrons, and was started from atomic densities.
The integration-grid spacing, exchange-kernel truncation radius, near/far split, pruning thresholds, PEXSI pole number and electronic temperature, and density-residual threshold are the same as for the 748-atom stack given in Sec.~\ref{sec:setup}, and no coarsening of the whole exchange grid was applied.
The outer exchange criterion was $5\times10^{-4}$~Ha and the final residual was $8.68\times10^{-7}$.

In the run on eight H200 GPUs, the whole calculation process, including preparation, took 4,499~s; of the SCF time, the 5 exchange-matrix builds took 2,990~s, and the 134 PEXSI evaluations, including the search for the chemical potential, took 993~s.
Host memory use was about 894~GiB summed over the 8 ranks (the peak in samples taken every 10~s).
This result is a single measurement, and since there is no fully converged result for the same $2\times2$ system on one H200, the parallel efficiency of the eight GPUs was not determined.
No final diagonalization was performed, and the result is not used for verifying the band gap or the LDOS of the $2\times2$ system.
\texttt{SC.HTolerance} was not included in the stopping criteria, and $\max|\Delta H_{ij}|$ at the last iteration was $2.91\times10^{-3}$~Ha.

\begin{table}[t]
\caption{Computation time of the HKMG stacks. HSE06, SZP, $\Gamma$ point. The times are wall-clock times of the self-consistent calculation and do not include the initial setup or the dense diagonalization after convergence. Because the number of GPUs and the calculation settings differ, the ratio of the times in the two rows does not represent the ratio of GPU performance or the parallel efficiency.}
\label{tab:time}
\footnotesize
\setlength{\tabcolsep}{2pt}
\begin{tabular}{@{}llllrr@{}}
\toprule
Cell & Atoms & GPU & SCF time & Iter. & Builds \\
\midrule
$1\times1$ & 748 & V100 (32~GB) $\times1$ & 3.99~h & 32 & 7 \\
$2\times2$ & 2,992 & H200 (141~GB) $\times8$ & 1.23~h (74.0~min) & 25 & 5 \\
\bottomrule
\end{tabular}
\end{table}

From the converged 748-atom stack we obtained the effective work function (Table~\ref{tab:ewf}).
From the layer-resolved states we determined the conduction-band edge in the Si region ($z=19.7$--$35.7$~\AA, the interval excluding the hydrogen-terminated surface and the Si$|$\sio{} interface), and added the electron affinity of Si, 4.05~eV~\cite{Allen1962}, to its difference from the Fermi level, $\Delta E_{\rm F}=0.69$~eV, to obtain 4.74~eV.\looseness=-1

Three uncertainties apply to this value.
First, the conduction-band edge is read as the point where the local density of states exceeds a fraction $f$ of the maximum value in that layer, and it depends on the choice of $f$.
When $f$ is varied from 0.02 to 0.05, the effective work function moves only from 4.721 to 4.757~eV, and even when widened from 0.01 to 0.10 only from 4.676 to 4.776~eV.
This is because Si is a crystalline layer and the edge is taken by averaging over eight intervals.
Applying the same rule to the 7-\AA-thick amorphous-like \sio{} layer, the gap moves by more than 1~eV over the same range, so we do not report numerical values of the gaps of individual layers or of band offsets in this work. The offsets in Sec.~\ref{sec:prior} are shown only to assess the effect of separating the interfaces.
Second, the systematic error of this reading rule itself has been estimated to be at most 0.12~eV at each edge by comparison with eigenvalues for another system (Si/\sio{}, 232 atoms), but there is no guarantee that the calibration extends to this system.
Also for published Si/\sio{} interface structures (128 and 217 atoms), the Si-side gaps read from the local density of states are 1.25~eV and 1.20~eV, almost equal to the 1.25~eV of bulk Si (Supplemental Sec.~S11).
Third, no dipole correction was applied in this calculation.
The stack exposes two surfaces with different work functions, hydrogen-terminated Si and TiN, and in a periodic cell without correction an artificial electric field remains across the vacuum.
When we repeat the calculation for the same structure with only the presence of the correction changed, the effective work function rises by 0.132~eV, from 4.702 to 4.834~eV, with HSE06.
With PBE it is 0.142~eV, and the difference between the two functionals stays at 0.010~eV, consistent with the correction being an electrostatic effect.
The change in the gap measured in the same six intervals of the Si region is only $0.0002\pm0.0073$~eV, so the correction shifts the potential in this region almost rigidly.

In this cell, however, the correction does not flatten the vacuum.
The correction introduces a step of 0.55~eV between the two exposed surfaces, but changes the slope of the vacuum potential by only 0.005~eV/\AA, and the remaining slope of 0.09~eV/\AA{} is the same with and without correction.
This is because the vacuum along the stacking direction is only 26~\AA, and neither surface reaches a flat region of the potential.
What the correction fixes is the step between the surfaces, not the flatness of the vacuum.
Since this correction was not applied to the main results, the value in Table~\ref{tab:ewf} is biased toward the low side by this amount.\looseness=-1

Values reported in prior work and in experiment are listed in Table~\ref{tab:ewf}.
The atomic structure was independently constructed with reference to the figure of the prior work and is not identical to it, and the band-edge reading rule of the prior work has not been published.\looseness=-1

\begin{table}[t]
\caption{Effective work function (EWF, in eV) of the HKMG stack. EWF $=\Delta E_{\rm F}+\chi$, where $\Delta E_{\rm F}=E_{\rm c}-E_{\rm F}$ is the Si conduction-band edge $E_{\rm c}$ minus the Fermi level $E_{\rm F}$ in the stack (positive when $E_{\rm c}$ is above $E_{\rm F}$) and $\chi=4.05$~eV is the measured electron affinity of Si. The lower four rows are values for different atomic structures and with different reading rules, and cannot be compared directly.}
\label{tab:ewf}
\footnotesize
\setlength{\tabcolsep}{3pt}
\renewcommand{\arraystretch}{1.1}
\begin{tabular}{@{}>{\raggedright\arraybackslash}p{3.0cm}>{\raggedright\arraybackslash}p{1.6cm}>{\raggedright\arraybackslash}p{3.3cm}@{}}
\toprule
Method & EWF (eV) & Structure \\
\midrule
This work (HSE06, SZP) & 4.74 & 748-atom stack built in this work \\
HSE06-LCAO~\cite{Khomyakov2021} & 4.4 & a different stack (coordinates not public) \\
LDA~\cite{Prodhomme2011} & 5.9--6.2 & three interfaces computed in separate cells \\
LDA + $G_0W_0$~\cite{Prodhomme2011} & 4.9--5.2 & same as above \\
Experiment~\cite{Prodhomme2011} & 4.2--4.9 & actual devices \\
\bottomrule
\end{tabular}
\end{table}

\subsection{Scale of development and results of verification}\label{sec:verif}
In the 37 days from 10 August to 15 September 2026, the period tallied for the initial development (32 of which had commits), 2,390 commits were made.
The implementation is 54,118 lines and the tests are 29,179 lines in 865 tests (Table~\ref{tab:loc}).
The design documents and agent reports are 390 files and 150,399 lines, 2.8 times the implementation code.
This tally does not include the additional patch used for the H200 run on 24 September or the subsequent verification and manuscript revisions.

\begin{table}[t]
\caption{Breakdown of the implementation (excluding blank lines and comment-only lines, and excluding automatically generated data tables).}
\label{tab:loc}
\footnotesize
\setlength{\tabcolsep}{3pt}
\begin{tabular}{@{}>{\raggedright\arraybackslash}p{5.4cm}rr@{}}
\toprule
Category & Lines & Fraction \\
\midrule
Production path (exchange matrix, PEXSI, dense diagonalization, SCF and mixing) & 26,960 & 49.8\% \\
Shared infrastructure (basis, grid, I/O, mathematics, matrices) & 22,763 & 42.1\% \\
Implemented and verified but unused in the results of this work & 4,395 & 8.1\% \\
\bottomrule
\end{tabular}
\end{table}

The unused 4,395 lines are the linear-scaling method based on the idempotency of the density matrix (2,744 lines), the Chebyshev expansion of the Fermi operator (1,069 lines), and others.
The former served as a scaffold that reproduces the CONQUEST tests and verifies the basis, grid, and Hamiltonian layers; the latter can treat metals, but its expansion order reaches 742 at an electronic temperature of 0.02~Ha and 4,683 at 1,000~K, so it was not adopted on cost grounds.
Both functioned as measurements that decided the choice of density-matrix solver.\looseness=-1

To catch errors in the generated code, we combined several independent verifications (Table~\ref{tab:verif}).

\begin{table}[t]
\caption{Verifications and examples of what they detected.}
\label{tab:verif}
\footnotesize
\setlength{\tabcolsep}{3pt}
\renewcommand{\arraystretch}{1.1}
\begin{tabular}{@{}>{\raggedright\arraybackslash}p{2.9cm}>{\raggedright\arraybackslash}p{5.2cm}@{}}
\toprule
Verification & Example detected \\
\midrule
865 unit tests and negative controls & An error that multiplied the magnetization by an unnecessary weight; a demonstration that a degenerate test lets the error pass \\
Bit-for-bit agreement before and after a refactoring & 151 previously reported claims of bitwise agreement were re-verified, and 21 did not reproduce \\
Agreement between solver paths & A case in which a configuration error shifted the triplet splitting by 33\% \\
Comparison with other codes & Discovery that the convergence criterion was designed to loosen with system size \\
Registration of thresholds before the calculation & A shift of 8.96~eV when the pruning threshold was loosened \\
Audit by an independent session & An error in which ``HSE'' was displayed while the exchange energy remained 0 \\
Run-time guards (about 1,245) & Refusing to compute instead of returning a wrong answer (``6\% error in energy, 40\% in forces'') \\
\bottomrule
\end{tabular}
\end{table}

We describe representative cases.
(i) The exchange-kernel truncation radius was short, and the kernel was cut while 48\% of its value remained, so a series of comparison calculations was not HSE06. The independent audit found this, and the corresponding claim was withdrawn.
(ii) The key of the convergence criterion had never been evaluated on the dense-diagonalization path, and the ``pass'' of five settings agreeing in all digits was itself the evidence of the anomaly.
(iii) A launch script silently overwrote the upper limit of the number of iterations, and the calculation was cut off at that limit.
(iv) The claim that ``under the same conditions this work is more accurate than other codes'' did not hold when the number of systems was increased from 8 to 10, and was withdrawn.

There are 131 commit messages that contain corrections and 27 that contain retractions, and 32.6\% of the agent reports mention errors.
Because configuration errors were found later, the results of 7 measurements were discarded and the measurements redone.

We now give the results for ``agreement between solver paths'' in Table~\ref{tab:verif}.
The solution obtained by pole expansion and selected inversion agrees with the solution of dense diagonalization for the same system.
For a 96-atom cell of cubic fluorite \hfo{}, the difference in the Harris--Foulkes energy was $1.9\times10^{-8}$~Ha and the difference in the converged gap 0.27~meV (Supplemental Sec.~S7).
The dense diagonalization in this comparison used the same truncation of the exchange matrix to the sparsity pattern, so this agreement does not cover the truncation error (Sec.~\ref{sec:exx}).
The density matrix itself, for the Si cubic supercell of 1,728 atoms, agrees among the three paths on the device with a maximum difference of $3.8\times10^{-15}$ or less over the nonzero elements of $H$, and also agrees with the external implementation libpexsi (Supplemental Sec.~S6).
This system is an insulator.
As a verification with fractional occupations, we fixed the same $H$ and $S$ obtained from an HSE06 calculation of 8-atom TiN, and compared the GPU version of PEXSI at an electronic temperature of 0.001~Ha with 30 poles against dense diagonalization.
There are three states with fractional occupations; with the output convention of an occupation upper limit of 2, the maximum absolute difference of the density matrix at the nonzero positions of $H$ and $S$ was $2.7\times10^{-10}$, and the error in the number of electrons $1.3\times10^{-9}$ electrons.
This is a verification of the solvers on a fixed matrix, and not a verification of the agreement of the full self-consistent calculation of TiN or of physical accuracy (Supplemental Sec.~S7).\looseness=-1

\section{Discussion}\label{sec:discussion}
\subsection{Relation to previous work}\label{sec:prior}
All of the methods used in this work are existing ones.
The reordering of the exchange matrix is of the same type as the CRI of CONQUEST~\cite{Nakata2020}, and the Poisson solve for each pair is also common to numerical-atomic-orbital implementations~\cite{Shang2010}.
The policy of splitting the screened kernel into short- and long-range parts and using a coarse grid, the construction of the truncated kernel, the pruning by the Cauchy--Schwarz bound and by the bound that uses the density matrix (Sec.~\ref{sec:fast}), the incremental build, the double loop with the exchange matrix fixed, Kerker preconditioning, and pole expansion with selected inversion are each established methods, with sources given in Sec.~\ref{sec:methods}.
The contribution of this work is to have put these together in one implementation in a form that satisfies the three conditions of metals, low-order scaling, and exact exchange simultaneously, to have run it on GPUs, and to have applied it to interfaces of $10^3$ atoms that contain metals.
QuantumATK has diagonalization-free solvers for periodic bulk, PEXSI and Chebyshev expansion (QuantumATK technical note~\cite{QuantumATKGPU}), but there is no report of using them together with exact exchange, and GPU acceleration is confirmed only for direct diagonalization and exact exchange (PARI), not for them.
The difference from this work is that we satisfy the three conditions in the general geometry of a periodic supercell, and that we give absolute times for HKMG (for GPU calculations of HKMG, the vendor publishes only speed ratios relative to CPU nodes).

The comparison with previous work on the same system needs care.
Khomyakov \textit{et al.} report that a 748-atom stack was solved in 9~h~\cite{Khomyakov2021}, but this is considered to be a value for CPU cores, and no machine type is stated.
The number of cores is also stated only for the 45~h of the 2,992-atom case, with 40 cores, and not for the 9~h of the 748 atoms.
The same product has a path that accelerates exact exchange on GPUs, and relative speedups for a larger stack are given in the product documentation, but absolute times are not public, and that configuration requires four GPUs and 80~GB or more of memory.
Although the functional used is the same HSE06, the evaluation of the exchange matrix is an identity decomposition with an auxiliary basis, which differs from the Poisson solves on a grid in this work.
The pseudopotentials, details of the basis, convergence conditions, and atomic structure also do not coincide.
The comparison in Fig.~\ref{fig:timing} is therefore a guide to the time required for a system of the same kind at a comparable scale, not a speed ratio between implementations.

The significance of being able to solve the system in one piece is not only speed.
The previous work that obtains the effective work function does not solve the stack in one piece; it computes the three interfaces in separate supercells and obtains the work function from the sum of the resulting band offsets~\cite{Prodhomme2011}.
No error estimate for this additivity is given, and the only basis cited is the thickness criterion of taking each slab 1--2~nm thick.
Solving the same structure both in one piece and in separated form allows the error of this approximation to be measured.\looseness=-1

We cut the stack of this work at the three interfaces, converged each independently, and compared with the single-piece calculation (Table~\ref{tab:split}).
For \hfo{}$|$TiN the two agree within 0.2~eV.
For Si$|$\sio{} they differ by 0.6~eV.
For \sio{}$|$\hfo{}, the separated value moves between $-2.03$ and $+1.16$~eV depending on how the window is taken, and does not become a quantity that can be compared with the single-piece $-0.81$ to $-0.57$~eV.

\begin{table}[t]
\caption{Valence-band offsets (eV) when the interfaces are solved in one piece and when they are solved separately. Each separated slab was converged independently (residuals $7.3\times10^{-7}$, $9.6\times10^{-7}$, and $8.2\times10^{-7}$). The offsets are shown only to assess the effect of separating the interfaces. Ranges are given from the minimum to the maximum obtained when the analysis window is varied.}
\label{tab:split}
\footnotesize
\setlength{\tabcolsep}{3pt}
\renewcommand{\arraystretch}{1.1}
\begin{tabular}{@{}>{\raggedright\arraybackslash}p{1.4cm}>{\raggedright\arraybackslash}p{2.25cm}>{\raggedright\arraybackslash}p{2.25cm}>{\raggedright\arraybackslash}p{2.0cm}@{}}
\toprule
Interface & One piece & Separated & Verdict \\
\midrule
Si$|$\sio{} & $+4.14$ & $+3.53$ & differ by 0.6~eV \\
\sio{}$|$\hfo{} & $-0.81\ldots-0.57$ & $-2.03\ldots+1.16$ & not comparable \\
\hfo{}$|$TiN & $-4.28\ldots-4.03$ & $-4.24\ldots-4.05$ & agree within 0.2~eV \\
\bottomrule
\end{tabular}
\end{table}

The cause of the breakdown cannot be isolated and measured as the non-additivity of dipoles.
When the stack is cut, an interface becomes a surface.
In the slab cut out on the \sio{} side, four states that appear on the oxygen atoms of the hydrogen-terminated bottom face become the valence-band edge for the rule that reads band edges.
A gap that should be 9~eV reads as 0.3~eV.
Moreover, no flat region over which to take an average remains.
The \sio{} layer in this structure is 7.1~\AA{} thick, thinner than the width needed to smooth out the interface potential, and is about 1.4 to 2.8 times thinner than the 1--2~nm condition that the previous work itself set.
The agreement for \hfo{}$|$TiN occurs because, even when cut out, \hfo{} retains all of its bonds, and TiN screens and pins the Fermi level.\looseness=-1

Therefore, for this structure, termination, and analysis conditions, a stable value could not be obtained from the split model.
We did not vary the thickness or the termination as controls, so isolating the cause is left for future work.
An implementation that can solve the system in one piece allows this judgment to be made for each individual structure.

\subsection{Remaining computational cost}\label{sec:remaining}
Most of the computation time is still occupied by the build of the exchange matrix.
There is room for reduction in both the number of pairs solved and the number of grid points per pair.
The former can be shrunk by strengthening the pruning that uses the magnitude of the density matrix, and the latter by making the grid used for the exchange term still coarser, but both are trade-offs with accuracy.
On the hardware side, we were able to run the 2,992-atom system by using multiple GPUs and devices with larger memory (Sec.~\ref{sec:hkmg}).
We have not evaluated the parallel efficiency of multiple GPUs from this measurement.
The density-matrix side is 5\% or less of the total for the 748-atom stack, but in the 2,992-atom run on eight H200 GPUs the PEXSI pole-sum evaluation alone occupied about 22\%.
Because the settings and devices differ from the single-GPU series below, we do not derive a size dependence from these two runs alone.
In the measurement of Fig.~\ref{fig:scaling}, the share of the time per iteration excluding the exchange-matrix build (the density matrix and the rest) is 0.5\% for 64 atoms, 2.5\% for 512 atoms, and 20\% for 1,728 atoms.
Assuming that the exponents of the measured range persist, extrapolating the fitted exponents (exchange matrix $N^{0.97}$, density matrix $N^{2.3}$), the time of one build and the time of one density-matrix iteration become equal at about 3,800 atoms for the settings of this series (80 poles).
However, the slope of the density matrix is steeper for larger systems, and extrapolating from the two points at 1,000 and 1,728 atoms (local slope 2.88) gives about 3,000 atoms.
If we ignore fixed costs and assume proportionality to the number of poles alone, the density-matrix cost for the settings of Sec.~\ref{sec:setup} (30 poles) becomes about $3/8$, and the crossings move to about 7,900 and 5,000 atoms, respectively.
For the quasi-two-dimensional series containing metal (Sec.~\ref{sec:scaling}), the exponent of the density matrix is also 2.8, and the expectation that it would be gentler for an interface geometry did not hold, at least for extending in the plane.
For systems larger than the crossing, the density matrix dominates and the target of speeding up changes.

Memory comes before time.
When we tried to solve the 2,992 atoms, the same stack extended $2\times2$ in the plane, with the same single V100 (32~GB) and 128~GiB of host memory, it could not be solved with any of three settings.
With the default settings the device memory runs out at the first iteration in which the exchange matrix is built.
Reducing the batch processing of the pair boxes from 4 to 1 changes neither where it fails nor the time to failure.
Making the grid of the exchange term 1.5 times coarser lets the device side pass, but then the host memory runs out at 125.9~GiB.\looseness=-1

In the breakdown, what does not fit on the device side is the window of the grid representation of the basis functions, 12.8~GiB, and the table of grid blocks, 13.0~GiB, and not the pair-box solver (5.7~GiB) or the density matrix (7.6~GiB).
On the host side the scattering catalog occupies 38.6~GiB and the grid representation of the basis functions 31.8~GiB.
Under these run conditions, a capacity constraint appeared on both the device and the host when the number of atoms was quadrupled.
The density matrix, which was 5\% or less of the total at 748 atoms, remains at 7.6~GiB on the device side even at this scale.
In this single-V100 configuration, the grid tables held for the exchange term were the main memory constraint.
On the other hand, in the eight-H200 run this $2\times2$ system was completed, but the sampled peak of host RSS was about 894~GiB, so a cost on the host side remains.

\subsection{Limitations}\label{sec:limits}
The calculations in this work have the following limitations.
The atomic structure of the HKMG stack was independently constructed with reference to the figure of the previous work and is not identical.
Numerical values of the band offsets and the Schottky barrier therefore cannot be directly compared with the previous work.
In addition, the exchange matrix is built with $K$ and $X$ truncated to the sparsity pattern of $H$ (Sec.~\ref{sec:exx}); we did not measure the convergence of the total energy, the gap, and the band offsets with respect to this truncation, which needs particular checking for the HKMG stack with its slowly decaying $K$ in the metal.

The band edge is read as the point where the local density of states exceeds a fixed fraction of the maximum in the layer; this rule is stable for crystalline and thick layers, but for the 7-\AA-thick amorphous-like \sio{} layer the gap moves by more than 1~eV depending on the choice of threshold.
This is why we do not report numerical values for the gaps and band offsets of the individual layers. The offsets in Table~\ref{tab:split} are shown only to assess the effect of separating the interfaces.
Moving to a procedure that takes the edges from eigenvalues and potential alignment~\cite{VanDeWalle1986} would solve this, but we have not implemented it in this work.\looseness=-1

This work applied a uniform HSE06 to the whole stack including TiN.
It is known that the mixing of exact exchange overestimates the bandwidth and the exchange splitting in metals~\cite{Paier2006}, and some previous work uses a dielectric-dependent hybrid functional whose mixing fraction is driven toward 0 in the metal region~\cite{Ness2024}.
There is also an example in which a stack containing TiN was solved with a uniform HSE06~\cite{Khomyakov2021}, and the effective work function of this work is also within the range of experimental values, but we have not evaluated how the error on the metal side propagates to interface quantities, and the function of varying the mixing fraction spatially is not implemented.\looseness=-1

The self-consistent calculations of HKMG were done at the $\Gamma$ point only, and the dispersion in the in-plane directions of the 748-atom system was incorporated only in the post-convergence diagonalization.
No final diagonalization was done for the 2,992-atom system.
The default basis is single-zeta plus polarization, and the difference from double-zeta plus polarization can exceed 0.1~eV in the band gap of bulk.
Because forces cannot be computed for hybrid functionals, no structural optimization was performed for the structures of this work.
The dipole correction was implemented and verified but was not applied to the calculation of the stack in the main text.
The cell is limited to orthorhombic, and structures with non-orthogonal cells cannot be treated.

The cost of the density matrix grows faster than the square of the number of atoms for three-dimensional systems, and even at 1,728 atoms the factorization is still close to a dense matrix (Sec.~\ref{sec:scaling}).
Even for the quasi-two-dimensional in-plane extension series, the measured exponent per PEXSI evaluation at a fixed number of poles is 2.8, and the advantage of the asymptotic complexity assuming nested dissection has not been demonstrated at this scale.\looseness=-1

\section{Conclusion}\label{sec:conclusion}
Applying a screened hybrid functional to a system of $10^3$ atoms that contains metals simultaneously requires obtaining the density matrix even for systems with fractional occupations, obtaining that density matrix without the cubic cost of diagonalization, and building the exchange matrix at a cost proportional to the system size.
In this work we newly implemented, in C++ and CUDA, the code \code{} that satisfies these three conditions, and showed that HSE06 calculations of this size are possible within a few hours.
The exchange matrix was assembled without forming four-center integrals, by solving the screened Poisson equation in a local box for each pair of overlapping orbitals, which made its cost proportional to the system size.
The density matrix was obtained by pole expansion and selected inversion, so that systems containing metals can be treated without diagonalization.
Both were executed on GPUs: one NVIDIA V100 (32~GB) for the 748-atom system and eight H200 GPUs for the 2,992-atom system.

For Si supercells, the build of the exchange matrix grew as the 0.97th power of the number of atoms, that is, almost proportionally, whereas the time per iteration of the density-matrix calculation grew with an exponent of 2.3.
For the in-plane extension (PBE, three points) of the quasi-two-dimensional HKMG stack containing metal, the time per PEXSI evaluation at a fixed number of poles grew with an exponent of 2.8, and the cost of the density matrix did not become gentler even in quasi-two dimensions.
As an application, we solved a 748-atom Si$|$\sio{}$|$\hfo{}$|$TiN gate stack with HSE06 and converged it on one V100 in 3.99~h (the previous report is 9~h, estimated to be on CPUs; the structure was constructed independently with reference to the previous study, and its atomic arrangement is not identical).
The $2\times2$ cell of 2,992 atoms, with four times as many atoms, also satisfied the stopping criteria set for the density residual and the outer exchange update in 25 iterations from atomic densities and 74.0~min on eight H200 GPUs.
From the layer-resolved local density of states of the 748-atom system, the distribution of states in each layer and the bending of the Si bands can be read.
The effective work function of the same system is 4.74~eV, and its variation with the threshold of the band-edge reading rule is 0.04~eV.
The effective work function lies in the same range as the 4.4~eV of the previous work and the 4.2--4.9~eV of experiment.
The mean absolute percentage error of the band gaps of 22 bulk semiconductors and insulators against experiment was 17.1\% for HSE06 in this work and 14.7\% for ABACUS, so the errors against experiment on this set were of comparable size.\looseness=-1

All of the methods used are existing ones, but combining them, or incorporating them into an existing code, takes effort.
The contribution of this work is to have implemented them on GPUs in a form that satisfies the three conditions simultaneously, and to have applied them to interfaces of $10^3$ atoms that contain metals.
The initial development of this implementation was done in about five weeks, from scratch, by an agent based on a large language model.
No human read the generated code.
To detect potential errors in the generated code, we verified it with a combination of unit tests, bit-for-bit agreement before and after refactoring, agreement between solver paths, comparison with other codes, and audits by independent sessions, and we also presented the record of the errors found and corrected in the process.\looseness=-1

The remaining tasks are a further reduction of the build cost of the exchange matrix, measuring and improving the parallel efficiency over multiple GPUs, structural optimization through an implementation of forces, and the treatment of exact exchange in the metal region.

\begin{acknowledgments}
The H200 calculations were performed on ABCI~3.0.
This work was supported by ABCI~3.0, which is provided by the National Institute of Advanced Industrial Science and Technology (AIST) and AIST Solutions Co., Ltd.
\end{acknowledgments}

\bibliographystyle{apsrev4-2}
\bibliography{refs}

\onecolumngrid
\clearpage
\onecolumngrid
\begin{center}
\textbf{\large Supplemental Material}
\end{center}
\twocolumngrid
\setcounter{table}{0}
\setcounter{figure}{0}
\renewcommand{\thetable}{S\arabic{table}}
\renewcommand{\thefigure}{S\arabic{figure}}
\renewcommand*{\theHtable}{supp.\arabic{table}}
\renewcommand*{\theHfigure}{supp.\arabic{figure}}
\begin{itemize}\itemsep0pt\parskip0pt
\item[S1] Convergence of the self-consistent calculation of a metal-containing slab. Residual history for the same PBE stack with the default mixing and with the modified preconditioning and mixing settings. The individual effects of the inner exchange iterations and of the reset of the mixing history are not separated on this system.
\item[S2] Band gaps of bulk semiconductors. HSE06 gaps of 22 systems calculated with the unit cell and a $k$-point mesh ($8^3$), comparison with ABACUS, FHI-aims, Quantum ESPRESSO, VASP, and experiment, mean absolute errors, and a comparison with PBE values (Fig.~S1). The parity plot against experiment is Fig.~1(b) of the main text.
\item[S3] Convergence with the $k$-point mesh. Gaps for $6^3$ and $8^3$ and their difference for the 22 systems; no extrapolated values are given for systems whose conduction-band minimum does not lie on a mesh point.
\item[S4] Convergence with the exchange-kernel truncation radius. Gap and total energy of Si (64 atoms) for radii from 7 to $24\,\bohr$.
\item[S5] Effect of each adopted method. Speedups of the methods that could be measured in individual controlled experiments (Table~S6), and, for the methods that could not be measured individually, what was measured and why the rest could not be (Table~S7).
\item[S6] Performance of the density-matrix solvers. Timing relative to the external implementation libpexsi for the same $H$, $S$, and chemical potential, and agreement of the density matrices.
\item[S7] Agreement between density-matrix solvers. Comparison of converged solutions for \hfo{}, and comparison of the GPU PEXSI with dense diagonalization for a fixed HSE06 matrix of TiN with fractional occupations.
\item[S8] Pole table and expansion error of the pole expansion.
\item[S9] Derivation of the correction for the coarse grid.
\item[S10] List of verifications and a summary of the errors detected.
\item[S11] Calculations with published interface structures. Valence-band offsets of Si(100)/\sio{} compared with literature values, and comparison of run time and memory with plane-wave Quantum ESPRESSO.
\item[S12] Course of development.
\end{itemize}

\suppsec{S1}{Convergence of the self-consistent calculation of a metal-containing slab}
The stack of Sec.~\ref{sec:hkmg} does not converge with the default mixing (no Kerker preconditioning, a linear-mixing coefficient of 0.5, a metric weight of 0, and a Pulay history of 8 iterations).
To confirm this, for the 748-atom HKMG stack we ran two calculations that differ only in the mixing settings, on the same computer (Table~\ref{tab:S1}).
The functional is PBE, the basis single-zeta plus polarization, the density matrix is obtained by pole expansion, and one GPU was used.
PBE, which contains no exchange matrix, was used in order to look at the behavior of the mixing alone.
The history of the residual and of the energy is given in Table~\ref{tab:S2}.

\begin{table}[b]
\caption{Two self-consistent calculations that differ only in the mixing settings. HKMG stack of 748 atoms, PBE.}
\label{tab:S1}
\footnotesize
\setlength{\tabcolsep}{4pt}
\renewcommand{\arraystretch}{1.1}
\begin{tabular}{@{}lllll@{}}
\toprule
Setting & Kerker & Mixing coeff. & Metric weight & Pulay history \\
\midrule
Default & none & 0.5 & 0 & 8 \\
This work & yes & 0.2 & 1.0 & 8 \\
\bottomrule
\end{tabular}
\\[0.3em]
\raggedright\scriptsize The Kerker parameter of this work is $q_0=0.1\,\bohr^{-1}$.
\end{table}

\begin{table}[b]
\caption{History of the residual and of the Harris--Foulkes energy. The two arms start from the same initial density.}
\label{tab:S2}
\scriptsize
\setlength{\tabcolsep}{3pt}
\renewcommand{\arraystretch}{1.05}
\begin{tabular}{@{}rllll@{}}
\toprule
 & \multicolumn{2}{c}{Default} & \multicolumn{2}{c}{This work} \\
\cmidrule(lr){2-3}\cmidrule(lr){4-5}
Iter. & Residual & $E$ (Ha) & Residual & $E$ (Ha) \\
\midrule
1 & $7.39\times10^{-4}$ & $-18876.294$ & $7.39\times10^{-4}$ & $-18876.294$ \\
2 & $6.65\times10^{-3}$ & $-65170.129$ & $3.55\times10^{-4}$ & $-18858.283$ \\
3 & $4.83\times10^{-3}$ & $-32865.530$ & $1.88\times10^{-4}$ & $-18853.463$ \\
4 & $6.31\times10^{-3}$ & $+26387.860$ & $1.16\times10^{-4}$ & $-18852.862$ \\
5 & $6.39\times10^{-3}$ & $+37947.027$ & $7.68\times10^{-5}$ & $-18852.467$ \\
6 & --- & --- & $5.16\times10^{-5}$ & $-18852.283$ \\
9 & --- & --- & $9.17\times10^{-6}$ & $-18852.157$ \\
24 & --- & --- & $7.26\times10^{-7}$ & $-18852.078$ \\
\\
\bottomrule
\end{tabular}
\end{table}

At the first iteration the two arms agree exactly.
This is because the mixing has not yet acted, which confirms that it functions as a control.
At the second iteration the total energy of the default setting jumps by a factor of 3.5 to a physically impossible value of $-87$~Ha per atom.
The residual also grows by an order of magnitude.
At the third iteration it is still at $-32865$~Ha, and at the fourth and fifth iterations it is $+26388$~Ha and $+37947$~Ha, changing even sign and continuing to diverge.
The calculation was stopped at this point.
With the setting of this work the residual falls monotonically, reaching $7.3\times10^{-7}$ at 24 iterations and $1.4\times10^{-7}$ at 40 iterations.
It runs to 40 iterations because this version also uses the changes in the Hamiltonian and in the density matrix in the criteria in addition to the density residual; the density side converged at 24 iterations.

This behavior is specific to metal slabs.
The cell length along the stacking direction is $205\,\bohr$, and for long-wavelength charge oscillations in the metal region, mixing without preconditioning is unstable.
Kerker preconditioning suppresses this by lowering the weight of small-wave-number components~\cite{Kerker1981}.
Applying the same preconditioning to an insulator leaves the number of iterations almost unchanged or slightly increased.

Note that this control experiment varies the presence of preconditioning, the linear-mixing coefficient, and the metric weight simultaneously.
The Pulay history length is 8 in both.
We have not separated which change is decisive by itself.
For the inner iterations and the reset of the mixing history with a hybrid functional, we also have not performed an individual control experiment on this system.
Individual measurements for insulators are given in Sec.~S5.

\suppsec{S2}{Band gaps of bulk semiconductors and insulators}
This section gives the values for each system of Sec.~\ref{sec:gap} (Fig.~\ref{fig:gap}) (Table~\ref{tab:S3}) and the detailed calculation conditions.
The structures are cubic conventional cells, the $k$ points a $\Gamma$-centered $8\times8\times8$ mesh, and the basis single-zeta plus polarization.
The pseudopotentials are ONCVPSP, the grid cutoff 50~Ha, the convergence criterion of the self-consistent calculation $10^{-7}$, the electronic temperature 0.001~Ha, and the density matrix was obtained by direct diagonalization.
The reference values were taken from the comparison table attached to the semiconductor benchmark set contained in the ABACUS distribution.
For 18 systems they are the values of Ref.~\cite{LinP2020}, and for the remaining four systems (BAs, Ge, InAs, InSb) they are the Materials Project values from VASP 5.4.4, for which Quantum ESPRESSO and FHI-aims values are not available.

The mean absolute error against experiment is 0.457~eV for this work, 0.457~eV for ABACUS, 0.415~eV for VASP, 0.487~eV for Quantum ESPRESSO, and 0.450~eV for FHI-aims.
The latter two are averages over 18 systems only; aligned to the 18 systems for which all five codes have values, they are 0.497~eV for this work, 0.519~eV for ABACUS, 0.476~eV for VASP, 0.487~eV for Quantum ESPRESSO, and 0.450~eV for FHI-aims.
The values of this work lie within the scatter of the reference codes.

Most of the error comes from three ionic insulators.
For LiF, NaCl, and MgS, all five codes fall 0.7--3.1~eV below experiment.
For LiF, the errors of 2.65--3.05~eV are more than 6 times the 0.40~eV spread between the codes, and for NaCl the errors of 2.05--2.15~eV are more than 20 times the 0.10~eV spread.
For MgS the spread between the codes is 0.50~eV, and the errors of 0.67--1.17~eV are only 1.3--2.3 times that.
The shortfall common to all codes suggests a property of the HSE06 functional, but we have not separated the contributions of the basis and the pseudopotentials.
Excluding these three systems, the mean absolute error becomes 0.196~eV for this work, 0.226~eV for ABACUS, 0.194~eV for VASP, 0.226~eV for Quantum ESPRESSO, and 0.171~eV for FHI-aims.

Comparing the values of this work directly with those of ABACUS, the mean absolute difference is 0.201~eV and the maximum difference is 0.531~eV (ZnS).
Both use numerical atomic orbitals as the basis, but ABACUS evaluates the exchange matrix by an identity decomposition with an auxiliary basis whereas this work uses Poisson solves on a grid, and the orbital shapes and the pseudopotentials also differ.

\begin{figure*}[t]
\includegraphics[width=0.88\textwidth]{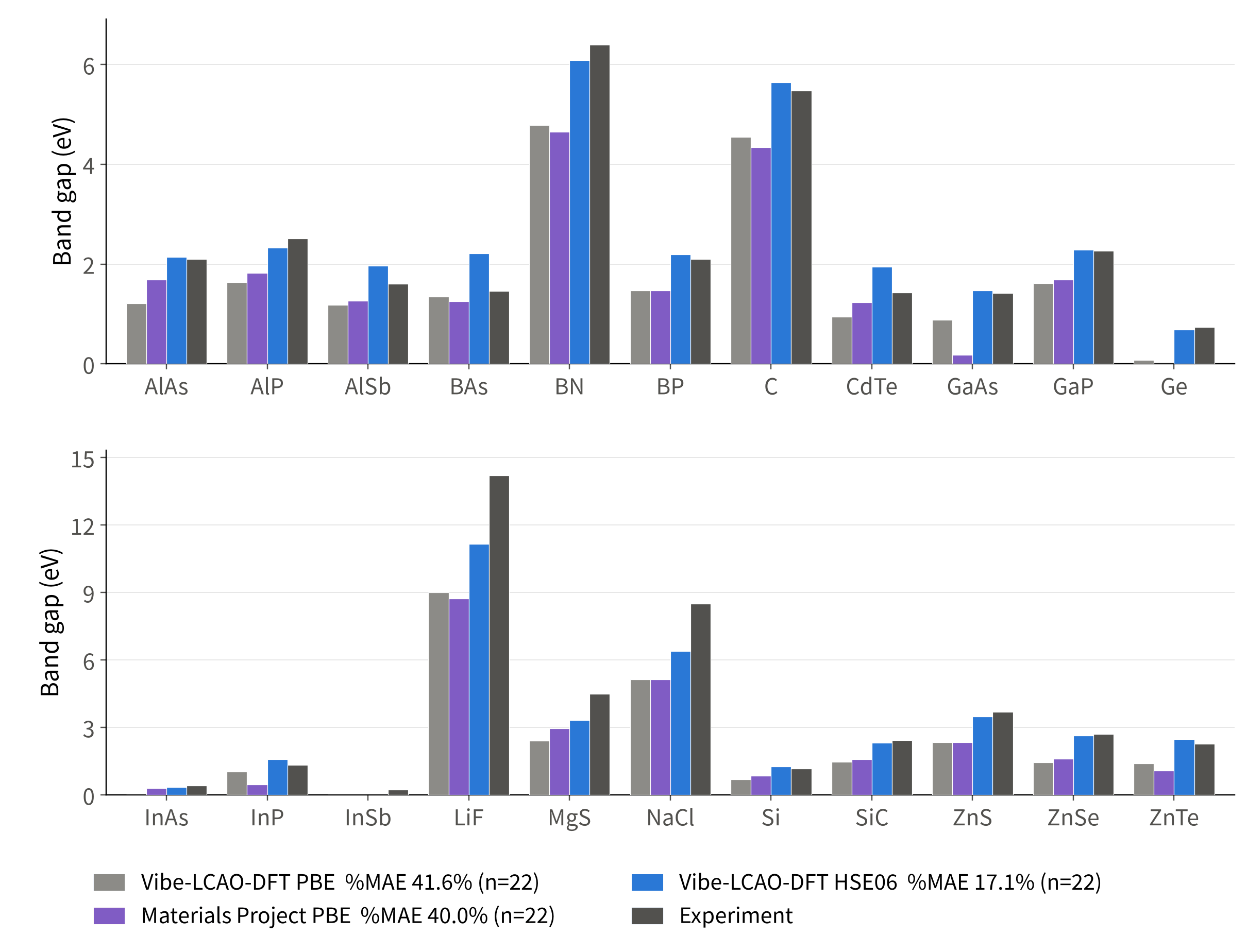}
\caption{PBE band gaps of the 22 bulk semiconductors and insulators. PBE of this work, PBE of the Materials Project, HSE06 of this work, and experiment are shown side by side. The systems are arranged alphabetically in two rows (first and second halves), and the vertical axis is taken for each row. The \%MAE in the legend is the mean absolute percentage error against experiment (the mean of $100\,|E_{\rm g}^{\rm calc}-E_{\rm g}^{\rm expt}|/E_{\rm g}^{\rm expt}$ over the 22 systems), as in Fig.~\ref{fig:gap}. The Materials Project values are recorded in the input table together with the mp-id of each system.}
\label{fig:S1}
\end{figure*}

For comparison, the same 22 systems were also calculated with PBE (Fig.~\ref{fig:S1}).
The conditions and the comparison with HSE06 are given in Sec.~\ref{sec:gap}.
The mean absolute difference from the Materials Project PBE values (VASP, PAW) is 0.22~eV.
This difference includes, in addition to the differences in basis and pseudopotential, the difference in lattice constants (the Materials Project uses PBE-optimized lattice constants, while this work uses those of the reference table), and is large for systems that are sensitive to the lattice constant, such as GaAs, InP, and InAs.

\begin{table}[t]
\caption{HSE06 band gaps (eV) of the 22 bulk semiconductors and insulators. This work uses cubic conventional cells and an $8\times8\times8$ $k$-point mesh. The reference values are from the comparison table of Ref.~\cite{LinP2020} for 18 systems; for the remaining four systems (BAs, Ge, InAs, and InSb) the VASP values are those of the Materials Project (VASP 5.4.4), and these four systems have no Quantum ESPRESSO or FHI-aims values (---); see Supplemental Sec.~S2. QE: Quantum ESPRESSO. $\Delta$ is the difference between this work and experiment.}
\label{tab:S3}
\footnotesize
\setlength{\tabcolsep}{1.6pt}
\renewcommand{\arraystretch}{1.0}
\begin{tabular}{@{}lrrrrrrr@{}}
\toprule
System & This work & ABACUS & VASP & QE & FHI-aims & Expt. & $\Delta$ \\
\midrule
Si & 1.25 & 1.20 & 1.30 & 1.17 & 1.20 & 1.17 & $+0.08$ \\
Ge & 0.68 & 0.65 & 0.75 & --- & --- & 0.74 & $-0.06$ \\
C & 5.64 & 5.53 & 5.32 & 5.32 & 5.37 & 5.48 & $+0.16$ \\
AlAs & 2.14 & 2.30 & 2.00 & 2.01 & 2.09 & 2.10 & $+0.04$ \\
AlP & 2.33 & 2.55 & 2.28 & 2.28 & 2.30 & 2.51 & $-0.18$ \\
AlSb & 1.96 & 2.19 & 1.61 & 2.03 & 1.75 & 1.60 & $+0.36$ \\
BAs & 2.21 & 1.94 & 1.84 & --- & --- & 1.46 & $+0.75$ \\
BN & 6.09 & 6.07 & 5.75 & 5.84 & 5.89 & 6.40 & $-0.31$ \\
BP & 2.20 & 2.16 & 2.08 & 2.05 & 2.05 & 2.10 & $+0.10$ \\
CdTe & 1.95 & 1.51 & 1.27 & 1.61 & 1.52 & 1.43 & $+0.52$ \\
GaAs & 1.47 & 1.02 & 1.33 & 1.10 & 1.33 & 1.42 & $+0.05$ \\
GaP & 2.28 & 2.40 & 2.32 & 2.31 & 2.31 & 2.26 & $+0.02$ \\
InAs & 0.35 & 0.34 & 0.39 & --- & --- & 0.41 & $-0.06$ \\
InP & 1.58 & 1.61 & 1.52 & 1.34 & 1.42 & 1.34 & $+0.24$ \\
InSb & 0.002 & 0.15 & 0.09 & --- & --- & 0.23 & $-0.23$ \\
SiC & 2.33 & 2.43 & 2.25 & 2.26 & 2.33 & 2.42 & $-0.09$ \\
ZnS & 3.48 & 2.95 & 3.30 & 3.03 & 3.12 & 3.68 & $-0.20$ \\
ZnSe & 2.64 & 2.16 & 2.28 & 2.23 & 2.27 & 2.70 & $-0.06$ \\
ZnTe & 2.47 & 2.15 & 1.88 & 2.30 & 2.15 & 2.26 & $+0.21$ \\
LiF & 11.15 & 11.30 & 11.55 & 11.54 & 11.44 & 14.20 & $-3.05$ \\
MgS & 3.33 & 3.79 & 3.78 & 3.83 & 3.83 & 4.50 & $-1.17$ \\
NaCl & 6.40 & 6.35 & 6.44 & 6.45 & 6.40 & 8.50 & $-2.10$ \\
\midrule
MAE & 0.457 & 0.457 & 0.415 & 0.487 & 0.450 & --- & --- \\
$n$ & 22 & 22 & 22 & 18 & 18 & 22 & --- \\
\\
\bottomrule
\end{tabular}
\end{table}

\suppsec{S3}{Convergence with the $k$-point mesh}
The bulk calculations in the main text and in Sec.~S2 used an $8^3$ $\Gamma$-centered mesh.
To check convergence, we also solved the same 22 systems with $6^3$ and compared them (Table~\ref{tab:S4}).
All other conditions are the same.

The median of the absolute differences is 0.53~meV and the maximum is 35.1~meV (C).
Only three systems, C, BP, and GaP, exceed 10~meV, and the remaining 19 are an order of magnitude smaller.
In all of them the conduction-band minimum is located away from $\Gamma$, and its position coincides with a point on neither the $6^3$ nor the $8^3$ mesh.
For C with the diamond structure, the conduction-band minimum lies on the $\Delta$ line near the Brillouin-zone boundary, and refining the mesh brings in points closer to the minimum, so the gap decreases.

The maximum of 35.1~meV corresponds to 8\% of the mean absolute error of 0.457~eV that this work has against experiment in bulk calculations.
The $8^3$ mesh is therefore sufficiently fine relative to the error of the functional itself.
Because we did not perform a calculation that directly determines the position of the conduction-band minimum, we do not give extrapolated values for systems whose minimum does not lie on the mesh.

\begin{table}[t]
\caption{Band gaps (eV) for the $k$-point meshes $6^3$ and $8^3$ and their difference. In descending order of the absolute value of the difference. The difference is the $8^3$ value minus the $6^3$ value, calculated before rounding.}
\label{tab:S4}
\footnotesize
\setlength{\tabcolsep}{4pt}
\renewcommand{\arraystretch}{1.0}
\begin{tabular}{@{}lrrr@{}}
\toprule
System & $6^3$ & $8^3$ & Difference (meV) \\
\midrule
C & 5.6728 & 5.6377 & $-35.1$ \\
BP & 2.1820 & 2.1961 & $+14.1$ \\
GaP & 2.2711 & 2.2841 & $+13.0$ \\
Si & 1.2454 & 1.2527 & $+7.3$ \\
BAs & 2.2156 & 2.2094 & $-6.3$ \\
AlSb & 1.9677 & 1.9628 & $-4.9$ \\
LiF & 11.1483 & 11.1504 & $+2.1$ \\
Ge & 0.6849 & 0.6829 & $-2.0$ \\
InAs & 0.3511 & 0.3502 & $-0.9$ \\
MgS & 3.3266 & 3.3273 & $+0.7$ \\
GaAs & 1.4740 & 1.4733 & $-0.7$ \\
ZnSe & 2.6440 & 2.6436 & $-0.4$ \\
InP & 1.5824 & 1.5821 & $-0.3$ \\
AlP & 2.3304 & 2.3303 & $-0.1$ \\
CdTe & 1.9461 & 1.9461 & $-0.1$ \\
ZnS & 3.4812 & 3.4811 & 0.0 \\
InSb & 0.0022 & 0.0022 & 0.0 \\
AlAs & 2.1373 & 2.1372 & 0.0 \\
ZnTe & 2.4694 & 2.4693 & 0.0 \\
SiC & 2.3255 & 2.3255 & 0.0 \\
BN & 6.0878 & 6.0878 & 0.0 \\
NaCl & 6.3959 & 6.3959 & 0.0 \\
\\
\bottomrule
\end{tabular}
\end{table}

\suppsec{S4}{Convergence with the exchange-kernel truncation radius}
We varied the truncation radius $r_{\rm cut}$ of the finite-radius closed form $F(G)$ given right after Eq.~\eqref{eq:ktilde} from 7 to $24\,\bohr$ and examined the convergence of the total energy and the band gap (Table~\ref{tab:S5}).
The system is a 64-atom cubic supercell of diamond-structure Si, the basis is single-zeta plus polarization, the functional is HSE06, and the calculation is at the $\Gamma$ point.
All other conditions are the same, and only $r_{\rm cut}$ was changed.

\begin{table}[t]
\caption{Total energy and band gap versus the exchange-kernel truncation radius $r_{\rm cut}$. Si, 64 atoms, SZP, HSE06, $\Gamma$ point. $\Delta E$ and $\Delta E_{\rm g}$ are the differences in the total energy per atom and in the gap from the values at $r_{\rm cut}=24\,\bohr$.}
\label{tab:S5}
\footnotesize
\setlength{\tabcolsep}{3pt}
\renewcommand{\arraystretch}{1.0}
\begin{tabular}{@{}rrrrr@{}}
\toprule
\hdr{$r_{\rm cut}$}{($\bohr$)} & \hdr{Total energy}{(Ha)} & \hdr{$\Delta E$}{($\mu$Ha/atom)} & \hdr{Gap $E_{\rm g}$}{(eV)} & \hdr{$\Delta E_{\rm g}$}{(meV)} \\
\midrule
7 & $-265.167245$ & $+533.1$ & 1.3822 & $-50.8$ \\
8.5 & $-265.184303$ & $+266.6$ & 1.4119 & $-21.1$ \\
10 & $-265.192407$ & $+139.9$ & 1.4184 & $-14.6$ \\
12 & $-265.195595$ & $+90.1$ & 1.4239 & $-9.1$ \\
16 & $-265.200118$ & $+19.5$ & 1.4315 & $-1.5$ \\
20 & $-265.201344$ & $+0.3$ & 1.4329 & $-0.1$ \\
24 & $-265.201363$ & 0.0 & 1.4330 & 0.0 \\
\\
\bottomrule
\end{tabular}
\end{table}

At $r_{\rm cut}=20\,\bohr$ the total energy agrees with that at $24\,\bohr$ to $0.3\,\mu$Ha per atom, and the gap to within 0.1~meV.
This is why $r_{\rm cut}=20\,\bohr$ was adopted for the stack in the main text.
At $16\,\bohr$ the deviation is $19.5\,\mu$Ha per atom and 1.5~meV in the gap, and at $12\,\bohr$ it is $90\,\mu$Ha and 9.1~meV.
We used $12\,\bohr$ for bulk semiconductors.
This 9~meV is 2\% of the mean absolute error of 0.457~eV against experiment.

The cost increases with the radius.
For the same system, one build of the exchange matrix takes 78~s at $r_{\rm cut}=7\,\bohr$ and 292~s at $24\,\bohr$.

\suppsec{S5}{Effect of each adopted method}
Table~\ref{tab:S6} shows measurements in which each of the methods used for the exchange-matrix build and the self-consistent calculation was switched on and off individually.
Only controlled measurements are listed here, with the same executable, the same input, and the same computer, with only the relevant key changed.
Methods that could not be measured individually are listed separately in Table~\ref{tab:S7}, with a statement of what could not be measured.

\begin{table*}[t]
\caption{Methods that could be measured individually. Each is a controlled experiment in which only one key was changed. For reference only (not a controlled comparison under identical conditions): the inner iterations with the exchange matrix fixed gave $1.47\times$ (32 $\to$ 14 builds) for $\alpha$-quartz \sio{} with 18 atoms; the two arms ran on different nodes and the same first build differs in speed by 36\%, so this is treated as a lower bound.}
\label{tab:S6}
\footnotesize
\setlength{\tabcolsep}{4pt}
\renewcommand{\arraystretch}{1.1}
\begin{tabular}{@{}>{\raggedright\arraybackslash}p{3.6cm}>{\raggedright\arraybackslash}p{3.4cm}>{\raggedright\arraybackslash}p{9.9cm}@{}}
\toprule
Method & Effect & System and conditions \\
\midrule
Exchange-matrix build on the GPU & $21.1\times$ (3,395 $\to$ 161~s) & Si, 64 atoms, SZ, $r_{\rm cut}=20\,\bohr$. Same executable, with only an environment variable changed. The CPU arm is 8 cores of a Xeon Gold 6254, and the GPU arm adds one V100 (16~GB) to it. $29.6\times$ at $r_{\rm cut}=28\,\bohr$, and $8.6\times$ for Si with 216 atoms. \\
Use of orbital-pair symmetry & $1.70\times$ (212.9 $\to$ 125.3~s) & Si, 64 atoms, SZ, a dedicated job on one A30 (24~GB). $1.68\times$ for Si with 216 atoms. The number of solve slots per pair falls from 1.977 to 1.000, and $\|X-X^{\mathsf T}\|$ goes from $2.9\times10^{-8}$ to $5.7\times10^{-16}$. \\
Inner iterations with the exchange matrix fixed & $2.41\times$ (5,022 $\to$ 2,088~s) & \hfo{}, 96 atoms, SZP, one V100 (32~GB). The number of builds falls from 19 to 7. \\
Near/far split & $1.88\times$ (387 $\to$ 206~s) & Si, 64 atoms, SZ, $r_{\rm cut}=28\,\bohr$, one V100 (16~GB). Counterproductive when the truncation radius is short: 2.2\% slower at $r_{\rm cut}=20\,\bohr$ ($150.39\pm0.09\to153.79\pm0.18$~s, measured alternately three times). Raising only the coarsening factor from 2 to 5 gives an 8.6\% speedup. \\
Pair pruning at the first build & $1.13\times$ (114.7 $\to$ 101.8~s) & Si, 64 atoms, SZ, a dedicated job on one V100 (16~GB). The pairs to be solved decrease by 14.1\%, and the difference in the exchange energy is $4.5\times10^{-9}$~Ha. \\
\bottomrule
\end{tabular}
\end{table*}

Among the near/far split, the split itself is not an approximation.
In the setting that does not coarsen the far component, the difference from no split is only $5.4\times10^{-8}\,\mu$Ha per atom.
When solved on the coarse grid, the difference increases to $1.5\times10^{-4}\,\mu$Ha per atom.
The source of the speedup is the coarsening and not the split itself.
Note that for the 748-atom stack the arm with the split turned off was cut off at the 4~h limit, so there is no wall-clock comparison at this scale.

The truncation radius itself also determines the amount of computation.
For the HKMG stack, shortening $r_{\rm cut}$ from 20 to $15\,\bohr$ reduces the wall-clock time by 19.3\%, but moves the exchange energy by 0.0963~Ha and shifts the peak positions of the density of states by 0.036--0.091~eV.
Because this straddles the peak-position criterion of 0.05~eV that this work adopted for acceptance, this setting was not adopted.

\begin{table*}[t]
\caption{Methods that could not be measured individually.}
\label{tab:S7}
\footnotesize
\setlength{\tabcolsep}{4pt}
\renewcommand{\arraystretch}{1.1}
\begin{tabular}{@{}>{\raggedright\arraybackslash}p{3.4cm}>{\raggedright\arraybackslash}p{6.9cm}>{\raggedright\arraybackslash}p{6.6cm}@{}}
\toprule
Method & What was measured & Why it could not be measured \\
\midrule
Truncation of the Coulomb kernel and closed-form $F(G)$ & Relative difference from the analytic form of $F(G)$ is $2.0\times10^{-15}$; the quadrature of the kernel takes 0.2~s once at the initial setup. & There is no untruncated Coulomb solver in the implementation, so there is nothing to compare against. \\
Pair pruning (steady state) & Number of pairs. For HKMG the preliminary screening drops 63.98\% of 22,940,716 pairs in 20.9~s. For Si with 64 atoms the overlap integral drops 12.1\%, and the diagonal bound of Cauchy--Schwarz drops no pair. & No run exists in which the pruning was turned off and the wall-clock time measured. \\
Incremental build & Within one run, a build in which the whole matrix was forcibly rebuilt took 1,247~s with 409,080 pairs, and the adjacent incremental build 539~s with 142,605 pairs. & There is no on/off control experiment. The first build is by definition always a full build, so the effect of the increment cannot be separated from the effect of the strengthening of the pruning. \\
Kerker preconditioning for metal slabs & With the default mixing it diverges at the third iteration (Harris--Foulkes $-1.3\times10^{5}$~Ha). With the settings that include the preconditioning it converges in 24 iterations and 563~s. & On this system four keys were moved simultaneously, and no record remains of a run in which only the preconditioning was turned off. There is an individual measurement for insulators, where the number of iterations increases slightly. \\
Reset of the mixing history & For Si with 64 atoms the number of exchange-matrix builds decreases from 4 to 3. The number of self-consistent iterations is unchanged at 6. & There is no individual measurement for systems containing metals. The wall-clock time was not recorded either. \\
\bottomrule
\end{tabular}
\end{table*}

The comparison of GPU and CPU includes the difference between devices.
The GPU arm is 8 cores plus one GPU, so it is not a difference of the code alone.
The two arms also do not agree bit for bit; they are designed to agree within $6\times10^{-10}\,\mu$Ha per atom.

\suppsec{S6}{Performance of the density-matrix solvers}
We compared the implementation of pole expansion and selected inversion with the external implementation libpexsi~\cite{Lin2014} under identical conditions.
The targets are four cubic supercells of diamond-structure Si (64, 216, 512, and 1,728 atoms; basis dimension $n=256$, 864, 2,048, and 6,912) with a single-zeta basis (SZ, 4 functions per Si).
The same $H$, $S$, chemical potential $\mu$, gap, and $\Delta E$ were passed to all implementations, with the number of poles fixed at 80 and the electronic temperature $\kB T=0.01$~Ha.
$\mu$ and the gap are the values obtained from dense diagonalization and are used in common by all implementations; the search for $\mu$ is not included in the comparison.
The measurements were made with one NVIDIA A30 (24~GB) and 8 cores of the same node.
This is a different device from the GPU used for the HKMG calculations in the main text.

The times are the total wall-clock time of the symbolic factorization and the pole loop (Table~\ref{tab:S8}).
The GPU path of this work uses the multifrontal method of Sec.~\ref{sec:pexsi} as its production path.
In the table, the values of this work (the GPU production path and the CPU path) are grouped in the left two columns, and the values of the external implementation libpexsi are shown separately in the right two columns.

\begin{table*}[t]
\caption{Wall-clock time (s) of the density-matrix solvers, for the same $H$, $S$, and $\mu$. Fill: fill ratio. The basis is SZ, which differs from the SZP of Sec.~\ref{sec:scaling} (the corresponding quantity for SZP is 78\% at 1,728 atoms).}
\label{tab:S8}
\footnotesize
\setlength{\tabcolsep}{5pt}
\renewcommand{\arraystretch}{1.1}
\begin{tabular}{@{}lrrrrrrr@{}}
\toprule
& & & & \multicolumn{2}{c}{This work} & \multicolumn{2}{c}{External (libpexsi)} \\
\cmidrule(lr){5-6}\cmidrule(lr){7-8}
System & Atoms & $n$ & Fill (\%) & GPU (production path) & CPU (8 threads) & 1 rank & 8 ranks \\
\midrule
Si~64 & 64 & 256 & 99.9 & 0.50 & 1.52 & 2.67 & 0.48 \\
Si~216 & 216 & 864 & 97.3 & 0.95 & 38.4 & 21.7 & 3.94 \\
Si~512 & 512 & 2,048 & 88.4 & 2.74 & 462 & 182 & 27.1 \\
Si~1,728 & 1,728 & 6,912 & 67.2 & 30.3 & 10,700 & 2,630 & 355 \\
\\
\bottomrule
\end{tabular}
\end{table*}

For 1,728 atoms the GPU path of this work is 86.7 times faster than libpexsi on one rank and 11.7 times faster on eight ranks.
For 512 atoms the factors are 66.6 and 9.9, and for 216 atoms about 23 and 4.1.
For 64 atoms it is about as fast as libpexsi on eight ranks; at this size the cost of transfer to the device and launch is comparable to the cost of the pole loop.

This difference is due to the device and not to the algorithm.
The path of this work that executes the same pole expansion and selected inversion on a CPU takes 10,700~s for 1,728 atoms, 4.1 times slower than libpexsi on one rank.
The speed comes from completing the factorization and the selected inversion on the GPU.

The GPU path of this work has three kinds of factorization.
The total wall-clock time for 1,728 atoms is 30.3~s for the multifrontal one (production path), 41.6~s for the dense one-supernode one, and 46.5~s for the sparse supernodal one.
For small systems with a fill ratio close to 100\% the dense path is faster, and for larger systems with a lower fill ratio the multifrontal one is faster.
The implementation makes this decision automatically with a fill-ratio threshold of 80\%.

The resulting density matrices agree regardless of the implementation.
For 1,728 atoms the maximum difference over the nonzero elements of $H$ is $3.8\times10^{-15}$ or less among the three paths of this work, $1.1\times10^{-11}$ between the GPU path of this work and libpexsi, and $2.9\times10^{-15}$ between libpexsi on one and on eight ranks.
Between the GPU path and the CPU path of this work it is $1.3\times10^{-13}$.
The difference between this work and libpexsi is three orders of magnitude larger than the differences within an implementation because the pole tables are generated differently.

\suppsec{S7}{Agreement between density-matrix solvers}
We confirmed that the solution obtained by pole expansion and selected inversion agrees with the solution of dense diagonalization of the same system.
The system is a 96-atom cell of cubic fluorite \hfo{}, with HSE06, single-zeta plus polarization, and a basis dimension of 992.
The same input was solved self-consistently by the two solvers.

The Harris--Foulkes energy by dense diagonalization is $-2799.460874611$~Ha and that by pole expansion is $-2799.460874630$~Ha, a difference of $1.9\times10^{-8}$~Ha, or 0.2~nHa per atom.
Both reached the same converged point in 22 iterations.

For the comparison of the band gaps we used the path that densely diagonalizes the converged $H$ and $S$ only once.
This path does not form a density matrix; it folds the sparse $H$ plus the exchange term to the $\Gamma$ point and solves the generalized eigenvalue problem.
For 96 atoms and a dimension of 992 it takes 0.292~s.
In the zero-temperature reading that separates the HOMO and LUMO by the occupation numbers, the gap from dense diagonalization is 4.366424~eV and that from the single diagonalization following the pole expansion is 4.366694~eV, a difference of 0.270~meV.
The acceptance threshold of 1~meV was registered before the calculation.

The agreement of the density matrix itself is shown in Sec.~S6.
For the 1,728-atom Si system of Sec.~S6, the maximum difference over the nonzero elements of $H$ is $3.8\times10^{-15}$ or less among the three paths on the device.

We did not adopt the method of reading the gap from the density of states given by the pole expansion.
The Lorentzian tail remains at 0.02--0.19\% of the maximum even at the edge of the window, and there is no interval in the window where the density of states vanishes, so the gap moves from 2.81~eV to 4.35~eV depending on the threshold.
There are also non-monotonic intervals in which the gap increases as the threshold is raised.
The gap is therefore not uniquely determined, and we chose to use a single diagonalization after convergence.

\suppsec{S7.1}{Comparison on a fixed matrix of TiN with fractional occupations}
From a spin-unpolarized HSE06 calculation of the 8-atom conventional cell of rocksalt TiN (Ti$_4$N$_4$, lattice constant 4.240~\AA), with an SZP basis of 88 orbitals, 68 electrons, and the $\Gamma$ point, we saved $H$ and $S$ at the fourth iteration, at which the first exchange matrix was built.
This generating calculation was deliberately stopped at 4 iterations in an unconverged state.
$H$ and $S$ were symmetrized and passed as the same matrix to both solvers, and the density matrix was obtained at an electronic temperature of 0.001~Ha, with the Fermi--Dirac distribution and an occupation upper limit of 2.
The output of this comparison uses $K_2=2K$, which includes the spin factor, and is distinguished from the $K$ with an occupation upper limit of 1 in Sec.~\ref{sec:basis}.
The GPU PEXSI used 30 poles of the optimized pole table, a half-width of the expansion window of 6~Ha, a gap parameter of 0, and no truncation, and the Fermi level was searched independently of the dense diagonalization.
One A30 (24~GB) and 8 CPU cores were used.

As the independent reference we used the SciPy/LAPACK generalized eigenvalue problem and a bisection search for the Fermi level.
It also agreed with the density matrix of the dense diagonalization of the original code to a maximum absolute difference of $1.5\times10^{-13}$.
With the occupation $2f$, there are three states with $10^{-3}<f<1-10^{-3}$, confirming that this is a matrix with fractional occupations.

\begin{table}[t]
\caption{Differences between the GPU PEXSI and the independent dense-diagonalization reference for the same fixed HSE06 matrix of TiN. The acceptance criteria were fixed before looking at the comparison results.}
\label{tab:S9}
\footnotesize
\setlength{\tabcolsep}{3pt}
\renewcommand{\arraystretch}{1.1}
\begin{tabular}{@{}>{\raggedright\arraybackslash}p{3.4cm}>{\raggedright\arraybackslash}p{2.5cm}>{\raggedright\arraybackslash}p{2.1cm}@{}}
\toprule
Quantity & Difference & Criterion \\
\midrule
Number of electrons (error from 68 electrons) & $1.3\times10^{-9}$ electrons & $<10^{-6}$ electrons \\
Fermi level & $5.5\times10^{-7}$~meV & $<1$~meV \\
Band energy $\Tr[K_2H]$ & $8.1\times10^{-11}$ Ha/atom & $<10^{-6}$ Ha/atom \\
One-electron free energy $E_{\rm band}-TS$ & $8.0\times10^{-12}$ Ha/atom & $<10^{-6}$ Ha/atom \\
Density matrix (maximum absolute difference at the nonzero positions of $H$, $S$) & $2.7\times10^{-10}$ & $<10^{-6}$ \\
\bottomrule
\end{tabular}
\end{table}

All criteria listed in Table~\ref{tab:S9} were met.
The maximum absolute difference of the density matrix between the dense diagonalization of the original code and the GPU PEXSI was also $2.7\times10^{-10}$.
We confirmed that the GPU factorization path was executed, that the search for the number of electrons converged, and that both solvers used the same matrix.
This is a comparison of density-matrix solvers on a fixed matrix, and does not show the convergence of the whole SCF of TiN, the general convergence with respect to temperature and number of poles, or the accuracy of physical properties.
The prior plan and the final comparison record were saved.

\suppsec{S8}{Pole table and expansion error of the pole expansion}
The poles $z_l$ and weights $w_l$ of Eq.~\eqref{eq:pole} are given as a rational approximation of the Fermi--Dirac distribution~\cite{Lin2009}.
In this work we used the table distributed with the PEXSI implementation as it is~\cite{Jia2017}.
The table is redistributed under the three-clause BSD license.

The table is indexed by four quantities: the number of poles $P$, the electronic temperature $\kB T$, the spread of eigenvalues $\Delta E$, and the gap.
At each iteration the implementation fixes these four to select the poles, and outputs the expansion error at that time.
For the HKMG stack calculation, $P=30$, $\kB T=0.001$~Ha, $\Delta E=6.0$~Ha, and the gap is 0 (because the system contains metal); the errors are $7.9\times10^{-9}$ in the density and $2.2\times10^{-9}$ in the energy.
Compared with the convergence criterion of the self-consistent calculation, $10^{-6}$, they are about two orders of magnitude smaller for the density and about three orders of magnitude smaller for the energy.

The behavior when the number of poles is increased was checked on another system.
For a 64-atom system at $\kB T=0.01$~Ha, with 40 poles the errors are $7.4\times10^{-8}$ in the density and $9.8\times10^{-7}$ in the energy; with 80 poles they are $3.3\times10^{-15}$ and $2.5\times10^{-14}$, and increasing to 160 poles leaves the density matrix unchanged bit for bit.
Under this condition the expansion is saturated at 80 poles.
However, the entropy term $-TS$ is more sensitive to the number of poles than the density matrix, differing by $2.2\times10^{-4}$~Ha between 40 and 80 poles.
This work makes no claim about the entropy, but when the number of poles is reduced, this is what fails first.

\suppsec{S9}{Derivation of the correction for the coarse grid}
The far component of Eq.~\eqref{eq:split} is solved on a grid coarser than the integration grid by a factor of $c$ per axis.
What is passed to the coarse grid is the average of the $c^3$ cells of the fine grid, and the returned potential is written back to the fine grid as piecewise-constant values.
These two operations are the same linear map $R$ and its adjoint $R^{\mathsf T}$ (the transpose with respect to the inner product weighted by the volume element of the grid; it writes the values of the coarse grid back as they are, without dividing by $c^3$), so the operator that actually acts is
\begin{equation}
R^{\mathsf T} F R ,
\label{eq:RFR}
\end{equation}
where $F$ is the convolution kernel on the coarse grid.
$R$ is the cell average, and its Fourier representation is the Dirichlet kernel along each axis,
\begin{equation}
\begin{gathered}
W_i(\Gvec) = \frac{1}{c}\,\frac{\sin(\pi j_i / n)}{\sin(\pi j_i / (n c))},\\
W(\Gvec) = \prod_{i=1}^{3} W_i(\Gvec) .
\end{gathered}
\label{eq:W}
\end{equation}
Here $n$ is the number of points per axis of the coarse grid and $j_i$ the wave-number index along axis $i$.
Equation~\eqref{eq:RFR} therefore corresponds to $\tilde F(\Gvec)\,|W(\Gvec)|^2$ in reciprocal space.
If the kernel is divided by $|W(\Gvec)|^2$ beforehand, this factor is exactly cancelled.
This is Eq.~\eqref{eq:corr}.

Without the correction, the kernel is blunted by $|W|^2$ each time it passes through the coarse grid.
This is a second-order smoothing, an avoidable error distinct from aliasing.
With the correction, what remains is only the component that truly folds back on the coarse grid.

The division is well conditioned.
The one-axis factor $W_i$ does not vanish inside the Brillouin zone of the box itself, and its minimum is $1/(c\sin(\pi/2c))$ ($0.707$ for $c=2$ and $0.667$ for $c=3$).
Because $W$ is the product over the three axes, its minimum is the cube of this: 0.354 for $c=2$ and 0.296 for $c=3$, so the largest value of the correction factor $1/|W|^2$ is 8.0 and 11.4, respectively.

This correction is equivalent to the influence function that particle-mesh Ewald methods use when assigning charges to the grid~\cite{Essmann1995,Ballenegger2012}.
The only difference is that what is assigned is not a point charge but the density of an orbital pair.

\suppsec{S10}{List of verifications and record of detected errors}
This section gives the breakdown of the verifications summarized in Sec.~\ref{sec:verif} and the record of detected errors.
The errors fall into two periods: those detected during development and those detected in the course of writing this paper.
The latter are included to show that the need to organize verification as a system does not end with the completion of the implementation.

The errors detected while writing this paper are listed in Table~\ref{tab:S10}.
In every case the error was not visible from reading the reports or existing records, and became apparent only by going back to the input file that was actually used, the raw log at run time, the original cited paper, or the source of the implementation.

\begin{table*}[t]
\caption{Errors detected while writing this paper, and the means of detection.}
\label{tab:S10}
\footnotesize
\setlength{\tabcolsep}{4pt}
\renewcommand{\arraystretch}{1.1}
\begin{tabular}{@{}>{\raggedright\arraybackslash}p{5.6cm}>{\raggedright\arraybackslash}p{6.2cm}>{\raggedright\arraybackslash}p{5.1cm}@{}}
\toprule
Error & Impact & Means of detection \\
\midrule
The run script for the published structure did not enable the GPU & The exchange matrix was built on the CPU, so the time could not be reported as ``one GPU'' & Looked directly at the device utilization in the running container and compared it with the claim \\
The run script for the band offsets had the same omission & Same as above & Same as above \\
15 input keys were ignored at submission & Intended as a setting with a stronger approximation, but a different setting was measured for 51~min & Compared the input file actually used with that of the reference run by diff \\
The input for the published structure did not contain the convergence measures & The 217-atom system stalled at a residual of $1.2\times10^{-3}$ and did not converge within 40 iterations & Read the history of the residual iteration by iteration \\
The effective work function was written as agreeing with experiment & It was a value from an extraction method that the project's own survey had concluded ``cannot be used for numerical claims'' & Re-read the survey record and re-measured the sensitivity to the threshold \\
The claim that convergence needs special measures had no control experiment on this system & It relied on measurements on insulators and on a lost record & Inventory of the measurements for each method \\
The mechanism of the pruning was described as Cauchy--Schwarz & In the measurement, that bound dropped no pair & Three-arm control measurement recorded during implementation \\
The factor 1/2 of the exchange energy for spin polarization was missing & The equation is off by a factor of 2 from the implementation & Read the convention in the source of the implementation \\
The pruning threshold was written as $10^{-5}$ & The run log says $10^{-6}$ & Searched the run log \\
The DOIs of two citations were wrong & One was a paper in another field and one did not exist & Checked the author surname and year of all 59 against bibliographic data \\
The regular expression that counts the iterations of the self-consistent calculation missed two-digit numbers & A calculation of 40 iterations was reported as 9 iterations & Another line in the log said ``over 40 iterations,'' and the numbers did not match \\
In measuring the shift due to the dipole correction, the extraction interval differed between the two arms & A point contaminated by the interface entered, and the shift came out small at 0.127~eV & Fixed the interval and re-measured, obtaining $0.142\pm0.013$~eV \\
\bottomrule
\end{tabular}
\end{table*}

Of the 12 items, 5 invalidate the measurement itself, 2 lack support for a claim in the main text, 3 are discrepancies between the description and the implementation, and 2 are errors on the measuring side.
The last 2 show that the tools that search for errors are themselves subject to verification.
Both lay in the procedure that reads the result, namely the regular expression that counts and the interval that cuts out the quantity, and not in the result itself.

What they have in common is that in every case the calculation did not terminate abnormally and returned plausible numbers.
A run without the GPU returned the correct answer slowly, a run with dropped keys returned the correct answer for a different setting, and a threshold-dependent extraction returned a number close to the literature value.
Abnormal termination helps verification, but for generated code and automated submission, the most costly errors do not terminate abnormally.

Representative examples of errors detected during development are given in Sec.~\ref{sec:verif}.
The rest of the record is not reproduced in this supplement; it is in the 131 commit messages containing corrections and the 27 containing retractions, and in the 32.6\% of the 390 agent reports that mention errors.

\suppsec{S11}{Calculations with published interface structures}
To compare the same quantities as interfaces computed with other tools, we calculated, with their published coordinates, interfaces whose atomic structures were published by previous work.
They are two superlattice models of the Si(100)/\sio{} interface, C-I (128 atoms) and D-III (217 atoms)~\cite{Bongiorno2003}, and two slabs of the GaAs/Ga$_2$O$_3$ interface (302 and 308 atoms)~\cite{Apergi2026}.
All structures were obtained from public records such as Materials Cloud.
The functional is HSE06, the basis SZP, and the calculations are at the $\Gamma$ point.
The stopping criterion for the change in the Hamiltonian was 2~meV.
The variation of the integration-grid spacing was 0.4--0.8\%.

For Si(100)/\sio{}, we obtained the local density of states at the center of the Si side and of the \sio{} side from the distribution along the stacking direction of each converged eigenstate, and obtained the valence-band offset (VBO) as the difference between their valence-band maxima (Table~\ref{tab:S11}).
The ranges obtained when varying the width of the analysis window, the threshold on the state weight, and the broadening and threshold of the local density of states are given in parentheses.
The Si-side gaps (1.25~eV and 1.20~eV) nearly coincide with the 1.25~eV of bulk Si in this work, which shows that the reading of the edges is reasonable.

\begin{table}[t]
\caption{Valence-band offset and gaps on each side (eV) of the Si(100)/\sio{} interface. This work: HSE06 (25\% exchange mixing), SZP. Parentheses: range when the analysis conditions are varied.}
\label{tab:S11}
\footnotesize
\setlength{\tabcolsep}{3pt}
\renewcommand{\arraystretch}{1.1}
\begin{tabular}{@{}>{\raggedright\arraybackslash}p{3.2cm}>{\raggedright\arraybackslash}p{1.7cm}>{\raggedright\arraybackslash}p{1.2cm}>{\raggedright\arraybackslash}p{1.3cm}@{}}
\toprule
System / method & VBO & Si gap & \sio{} gap \\
\midrule
This work, Model C-I (128 atoms) & 3.60 (3.57--3.68) & 1.25 & 7.70 \\
This work, Model D-III (217 atoms) & 2.73 (2.31--2.89) & 1.20 & 6.48 \\
PBE0 (25\% mixing)~\cite{Alkauskas2008} & 3.3 & --- & --- \\
PBE0 (mixing tuned for each material)~\cite{Alkauskas2008} & 4.4 & --- & --- \\
Experiment & 4.3--4.5 & 1.12 & 8.9 \\
\bottomrule
\end{tabular}
\end{table}

\begin{table*}[t]
\caption{Calculations on published interface structures. The two Si/\sio{} systems are on one V100-SXM2 32~GB for both codes, and the two GaAs/Ga$_2$O$_3$ systems of this work are on one A30 24~GB. Times are wall-clock times of the entire calculation process including preparation and termination. The gap is the $\Gamma$-point HOMO--LUMO gap of the whole cell.}
\label{tab:S12}
\footnotesize
\setlength{\tabcolsep}{5pt}
\renewcommand{\arraystretch}{1.1}
\begin{tabular}{@{}llrrr@{}}
\toprule
System (atoms) & Code & Time (s) & GPU memory (GiB) & Gap (eV) \\
\midrule
Si/\sio{} C-I (128) & This work & 752 & 4.0 & 1.569 \\
Si/\sio{} C-I (128) & Quantum ESPRESSO & 76 & 10.8 & 1.414 \\
Si/\sio{} D-III (217) & This work & 1,644 & 6.2 & 1.488 \\
Si/\sio{} D-III (217) & Quantum ESPRESSO & 390 & 26.7 & 1.343 \\
GaAs/Ga$_2$O$_3$ As-O rich (308) & This work & 8,196 & 8.2 & 1.236 \\
GaAs/Ga$_2$O$_3$ As-O rich (308) & Quantum ESPRESSO & \multicolumn{3}{p{0.42\textwidth}}{Estimated to exceed the capacity of one V100 32~GB (120~GB or more). Time and gap not measured.} \\
GaAs/Ga$_2$O$_3$ Ga-O rich (302) & This work & 7,842 & 8.1 & 0.825 \\
GaAs/Ga$_2$O$_3$ Ga-O rich (302) & Quantum ESPRESSO & \multicolumn{3}{l}{Same as above.} \\
\bottomrule
\end{tabular}
\end{table*}

The VBO of C-I in this work differs by 0.3~eV from the literature value of PBE0 with the same mixing fraction.
Because the functionals, structures, basis, and other conditions differ, the error of the implementation cannot be identified from this difference alone.
That the \sio{}-side gap is below the experimental value agrees with the known tendency of a functional with 25\% mixing to underestimate the gap of \sio{}.
That the VBO of D-III is 0.9~eV smaller than that of C-I is considered to be because the Si layer is thinner (13~\AA{} against 17~\AA{} for C-I) and the effect of confinement is larger, but the structure of the oxide also differs (D-III is amorphous, C-I is an ordered structure), and the two contributions have not been separated.
The comparison with literature values is a reference comparison and is not counted as verification on the same structure with the same functional.

For the two GaAs/Ga$_2$O$_3$ slabs, the run time, the memory, and the $\Gamma$-point gap of the whole cell are given in Table~\ref{tab:S12}.
Because the band edges of each layer are sensitive to the choice of the analysis window and to the degree of localization of the states, we do not report quantitative values of the VBO and the conduction-band offset.

We also calculated the same structures with plane-wave Quantum ESPRESSO (7.4.1, GPU version), and compared the run time and the memory for Si/\sio{} on the same computer (one V100-SXM2 32~GB) (Table~\ref{tab:S12}).
The measurement of this work for GaAs/Ga$_2$O$_3$ is a separate run on one A30 (24~GB) and is not included in the same-computer comparison.
The pseudopotentials, structures, and functionals are the same; Quantum ESPRESSO used a cutoff of 70~Ry for the wavefunctions and the exchange operator and adaptively compressed exchange, and its \texttt{conv\_thr} was matched to the error estimate in the Hartree metric computed from the difference between input and output densities at the last iteration of this work, $1.16\times10^{-3}$~Ry for C-I and $1.14\times10^{-3}$~Ry for D-III.
The density residual itself is defined differently in the two codes, and the criterion for the outer exchange update is not identical either.

For Si/\sio{} of about 200 atoms, Quantum ESPRESSO is 4--10 times faster than this work.
Even when the convergence threshold of Quantum ESPRESSO is tightened by a factor of 100, it is still 3--4 times faster, and for insulators of this size the combination of plane waves and adaptively compressed exchange is advantageous.
On the other hand, the increase in time from 128 to 217 atoms is 5.1-fold for Quantum ESPRESSO and 2.2-fold for this work, and the GPU memory of Quantum ESPRESSO reaches 26.7~GiB at 217 atoms (83\% of a V100 32~GB).
For the two Si/\sio{} models (C-I and D-III), the gap of the whole cell is 0.15~eV larger in this work than in Quantum ESPRESSO, with the difference nearly constant ($+0.155$ and $+0.146$~eV); the incompleteness of the SZP basis is considered one of the factors in the difference, but no verification separating it from differences due to other settings was performed.
For the GaAs/Ga$_2$O$_3$ slab of about 300 atoms, partly because it contains a vacuum layer, the memory estimate for Quantum ESPRESSO exceeded the capacity of one V100 32~GB.
This work calculated it with about 8~GiB on one A30.

\onecolumngrid
\suppsec{S12}{Course of development}
The course of development is shown in Table~\ref{tab:S13}. All dates are in 2026.

\begin{table}[!ht]
\centering
\caption{Course of development.}
\label{tab:S13}
\footnotesize
\setlength{\tabcolsep}{5pt}
\renewcommand{\arraystretch}{1.1}
\begin{tabular}{@{}>{\raggedright\arraybackslash}p{68pt}%
                  >{\raggedright\arraybackslash}p{\dimexpr\linewidth-210pt-4\tabcolsep\relax}%
                  >{\raggedright\arraybackslash}p{142pt}@{}}
\toprule
Date & Content & Main systems used for verification \\
\midrule
Aug~7 & Plan to implement an $O(N)$ DFT code from scratch in C++ with reference to CONQUEST. The first target was agreement with CONQUEST for Si with 8 atoms. & Si \\
\addlinespace[2.5pt]
Aug~10--18 & The first target was achieved. Extended to stress, parallelization, and large-scale Si. & Diamond, AlP, water, and Si/\sio{} interfaces added \\
\addlinespace[2.5pt]
Aug~19--Sep~4 & GPU implementation and HSE06 were implemented. To make metals an application target, an SCF loop using PEXSI was implemented. & GaAs and Al added \\
\addlinespace[2.5pt]
Sep~7--15 & Calculations for HKMG. & HKMG \\
\addlinespace[2.5pt]
Sep~14--18 & Comparison of the band gaps of the 22 systems in Fig.~\ref{fig:gap}; calculations for the paper. & The 22 systems of Fig.~\ref{fig:gap} \\
\bottomrule
\end{tabular}
\end{table}

\end{document}